\documentclass{iopjournal}

\usepackage{amsmath,amssymb,amsthm}
\usepackage{booktabs}
\usepackage{braket}

\theoremstyle{definition}
\newtheorem{dfn}{Definition}[section]
\newtheorem{prop}[dfn]{Proposition}

\newcommand{\Fix}{\operatorname{Fix}}
\newcommand{\TT}{\mathbb{T}}

\newcommand{\DP}{\mathrm{D}P}

\newcommand{\cG}{\check{G}}
\newcommand{\cRA}{\check{R}_{\mathrm A}}
\newcommand{\cRB}{\check{R}_{\mathrm B}}
\newcommand{\cRC}{\check{R}_{\mathrm C}}
\newcommand{\cRCp}{\check{R}'_{\mathrm C}}

\newcommand{\tr}{\operatorname{tr}}

\begin{document}

\articletype{Paper}

\title{Reversibility, resonances, and routes to chaos in four-oscillator Kuramoto networks}

\author{Haruma Furukawa$^{1,*}$\orcid{0009-0002-8478-9821} and Toshio Aoyagi$^{1}$}

\affil{$^{1}$ Graduate School of Informatics, Kyoto University, Kyoto 606-8501, Japan}

\affil{$^{*}$Author to whom any correspondence should be addressed.}

\email{furukawa.haruma.64n@st.kyoto-u.ac.jp}

\begin{abstract}
We study four Kuramoto oscillators with equally spaced natural frequencies on the ten frequency-labeled trees that are inequivalent under frequency reversal.
Chaos is most pronounced in the Topaj--Pikovsky system and two systems introduced here.
All three phase-difference flows are reversible, and periodic orbits invariant under a reversing symmetry have unit Jacobian determinant over the period.
In the Topaj--Pikovsky system, a graph automorphism that reverses the frequency ordering gives rise to an additional reversing symmetry with a one-dimensional fixed set on the Poincar\'e section.
A shearless torus organizes a sequence of resonances, whose onset coupling strength is predicted by averaging to scale as the inverse square root of the period, consistent with the numerics.
Among the resonances examined up to period twelve, departures from unit determinant occur just after the births of even periods and, on the invariant diagonal, in narrow coupling windows for even and odd periods alike.
In the other two systems, the reversing symmetries have isolated fixed points on the section and the averaged rotation number is independent of the orbit; resonances are confined to narrow coupling windows, periodic orbits come in pairs with reciprocal determinants, and attracting invariant circles are paired with repelling partners. 
In the systems studied, these differences are captured by the dimension of the fixed sets and the twist of the averaged system, and the conservative-type behavior coincides with the existence of the frequency-reversing automorphism.
\end{abstract}

\section{Introduction}
Fifty years after its introduction, the Kuramoto model~\cite{Kuramoto1975,Kuramoto1984} remains a standard setting for the study of synchronization phenomena~\cite{Strogatz2000,Acebron2005,PikovskyBook2001,Rodrigues2016}.
Its most classical example is
\begin{align}\label{eq:kuramoto}
    \dot{\theta}_i=\omega_i+\frac{k}{N}\sum_{j=1}^{N}\sin(\theta_j-\theta_i),
\end{align}
in which the oscillators synchronize as the coupling strength $k$ is increased.
Many fruitful results on the Kuramoto model have been obtained in the thermodynamic limit~\cite{Strogatz1991,Strogatz1992,OttAntonsen2008,Chiba2015}.

For a finite number of oscillators, the results are more limited.
In the classical Kuramoto model~\eqref{eq:kuramoto}, it is known that increasing $k$ does not lead monotonically to synchronization: chaos appears at intermediate values of $k$~\cite{Maistrenko2005,Popovych2005,Bick2011}.
It has also been observed that even small modifications of the system readily produce chaos~\cite{Bick2018,Karatetskaia2025}.
A representative example is the Topaj--Pikovsky system~\cite{Topaj2002}, which is known to exhibit quasi-conservative behavior as a consequence of its reversibility~\cite{Altmann2006,Gonchenko2017}.
How these consequences of reversibility depend on the structure of the coupling graph---that is, how the dynamics changes when only the graph is replaced while the natural frequencies are kept fixed---has, however, not been investigated systematically.

In this work we study the Kuramoto model with $N=4$ oscillators whose natural frequencies are equally spaced, for all connected graphs with the minimal number of edges, three (ten graphs up to symmetry, including the Topaj--Pikovsky system).
The largest Lyapunov exponent becomes markedly positive for three of the graphs (which we call systems A, B, and C), and all three reduced flows are reversible.
By means of a Poincar\'e section, the dynamics reduces to a reversible two-dimensional map.
We show that the way reversibility manifests itself divides these three systems into two classes.
The division is governed by the following two indicators: (i) the dimension of the fixed-point set of the reversing symmetry induced on the section (zero-dimensional for A and B, one-dimensional for C), and (ii) whether the twist of the averaged system vanishes identically (A and B) or only on an isolated curve (C).

In system C, where the fixed-point set is one-dimensional and the twist vanishes only on the shearless curve, a conservative-type route to chaos is realized: $\cRCp$-invariant periodic orbits persist while satisfying $\det\mathrm{D}P^q=1$ exactly, and the resonances are organized on the extremal curve of the rotation number (the shearless torus) according to the phenomenology of nontwist systems~\cite{delCastilloNegrete1996,Altmann2006,Wurm2005}.
The onset of each resonance is predicted by the scaling law obtained from averaging.
The breaking of conservativity is confined to isolated windows, and we find that its occurrence follows a rule determined by the parity of the denominator of the resonance.

In systems A and B, by contrast, where the fixed-point set is zero-dimensional and the twist vanishes identically, all periodic orbits and invariant closed curves appear, at generic parameters, as attracting--repelling twin pairs, and resonances are realized only in windows of $k$ of small measure where the rotation-number band crosses a rational value.
The internal structure of the windows falls into several bifurcation patterns, and chaos becomes manifest around the events in which a pair of invariant closed curves is created and annihilated on the fixed-point set.
The fact that the section dynamics of A and B, whose graphs are different, closely resemble each other, while those of A and C, whose graphs are similar, differ, shows that the resemblance does not follow the graph structure as such; in the three systems studied, the differences are accounted for by the two indicators above.

The paper is organized as follows.
Section~\ref{ref:model} introduces the model, and Section~\ref{sec:reversibility} summarizes the reversibility of the three systems and the constraints it imposes on periodic orbits.
In Section~\ref{sec:analysis} we show, by near-identity transformations, that the slow dynamics is Hamiltonian, and determine whether the twist vanishes identically or only on an isolated curve together with the resonance scaling law for C.
Section~\ref{sec:C} reports the dynamics of system C (the organization of resonance chains, quasi-conservativity and its breakdown, and the onset of chaos) and tests the predictions of the averaging.
Section~\ref{sec:AB} reports the dynamics of systems A and B (the sweep of the rotation number, the bifurcation patterns of the resonance windows, the birth and death of invariant closed curves, and the onset of chaos), completing the contrast with C.
Section~\ref{sec:discussion} is devoted to discussion and Section~\ref{sec:conclusion} to conclusions.

\section{Model}
\label{ref:model}
We consider the four-oscillator Kuramoto model on an undirected graph:
\begin{align}\label{eq:model}
    \dot\theta_i=\omega_i+\frac{k}{4}\sum_{j=1}^{4}A_{ij}\sin(\theta_j-\theta_i).
\end{align}
Here $A_{ij}\in\{0,1\}$ encodes the graph structure and satisfies $A_{ij}=A_{ji}$.
The natural frequencies $\omega_i$ are equally spaced, and throughout the paper we fix $\omega_i=-1+2(i-1)/3$.
The frequency spacing is $\Delta\omega = 2/3$.

\begin{figure}[thbp]
    \centering
    \includegraphics[width=0.95\linewidth]{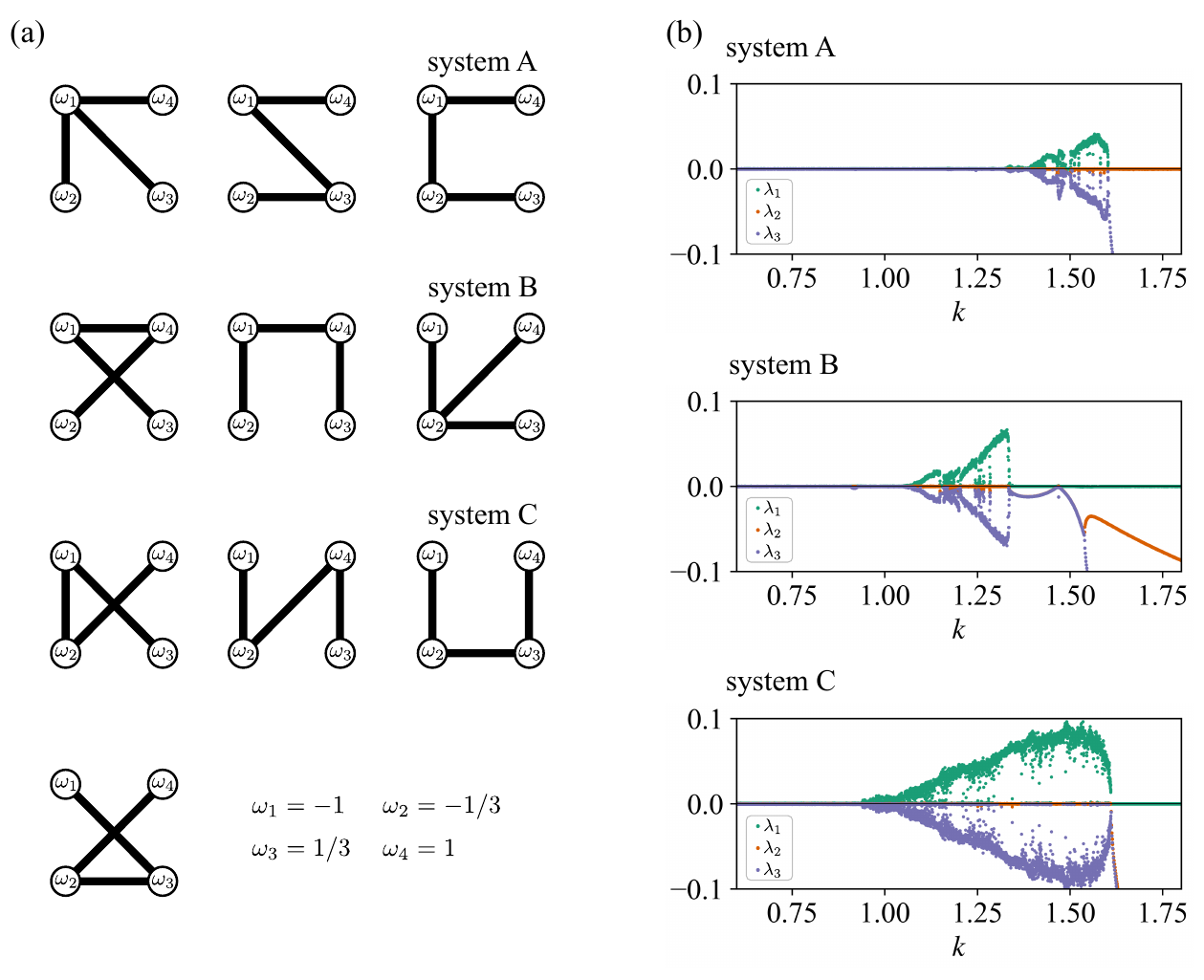}
    \caption{
      (a) A list of the ten connected graphs we consider.
      (b) Lyapunov spectra of systems A, B, and C. The Lyapunov exponents are computed for five random initial conditions, all of which are plotted as dots.}
    \label{fig:LS}
\end{figure}

The minimal number of edges that makes the graph connected is $3$.
Up to symmetry, it suffices to consider the ten three-edge networks shown in Fig.~\ref{fig:LS}(a).
Numerically, the largest Lyapunov exponent becomes markedly positive for three of the graphs (Fig.~\ref{fig:LS}(b)).
We name these three systems
\begin{equation}
  \mathrm{A}:\ \mbox{the chain } 4\!-\!1\!-\!2\!-\!3,\qquad
  \mathrm{B}:\ \mbox{the star centered at oscillator 2},\qquad
  \mathrm{C}:\ \mbox{the chain } 1\!-\!2\!-\!3\!-\!4.
  \label{eq:graphs}
\end{equation}
The Lyapunov spectra for all ten graphs, together with supplementary remarks, are given in Appendix~\ref{app:LS}.

Introducing the phase differences $\psi_i=\theta_{i+1}-\theta_i$ ($i=1,2,3$), Eq.~\eqref{eq:model} reduces to a flow on $\TT^3=(\mathbb{R}/2\pi\mathbb{Z})^3$.
With the abbreviations $s_i=\sin\psi_i$, $s_{23}=\sin(\psi_2+\psi_3)$, and $s_{123}=\sin(\psi_1+\psi_2+\psi_3)$:
\begin{eqnarray}
  \mathrm{A}:\quad
  &\dot\psi_1 = \Delta\omega + \frac{k}{4}(-2s_1+s_2-s_{123}),\quad
  \dot\psi_2 = \Delta\omega + \frac{k}{4}(s_1-2s_2),\quad
  \dot\psi_3 = \Delta\omega + \frac{k}{4}(s_2-s_{123});
  \label{eq:redA}\\[2pt]
  \mathrm{B}:\quad
  &\dot\psi_1 = \Delta\omega + \frac{k}{4}(-2s_1+s_2+s_{23}),\quad
  \dot\psi_2 = \Delta\omega + \frac{k}{4}(s_1-2s_2-s_{23}),\quad
  \dot\psi_3 = \Delta\omega + \frac{k}{4}(s_2-s_{23});
  \label{eq:redB}\\[2pt]
  \mathrm{C}:\quad
  &\dot\psi_1 = \Delta\omega + \frac{k}{4}(-2s_1+s_2),\quad
  \dot\psi_2 = \Delta\omega + \frac{k}{4}(s_1-2s_2+s_3),\quad
  \dot\psi_3 = \Delta\omega + \frac{k}{4}(s_2-2s_3).
  \label{eq:redC}
\end{eqnarray}

For the analysis we use the Poincar\'e sections
\begin{equation}
  \Sigma_\mathrm{A}=\{\psi_2=3\pi/2\},\qquad
  \Sigma_\mathrm{B}=\{\psi_3=0\},\qquad
  \Sigma_\mathrm{C}=\{\psi_2=3\pi/2\}.
  \label{eq:sections}
\end{equation}
These sections are chosen so that they are preserved by the reversing symmetries, as discussed in Section~\ref{sec:reversibility}.
Moreover, the flow crosses these sections everywhere in the same direction:
on $\Sigma_\mathrm{A}$ we have $\dot\psi_2=\Delta\omega+\frac{k}{4}(s_1+2)>0$,
on $\Sigma_\mathrm{B}$ we have $\dot\psi_3=\Delta\omega>0$,
and on $\Sigma_\mathrm{C}$ we have $\dot\psi_2=\Delta\omega+\frac{k}{4}(s_1+2+s_3)>0$.
We denote the Poincar\'e maps by $P_\mathrm{A},P_\mathrm{B},P_\mathrm{C}$ (or simply $P$ when the context is clear), and take the section coordinates $(u,v)=(\psi_1,\psi_3)$ for A and C, and $(u,v)=(\psi_1,\psi_2)$ for B.

\section{Reversible dynamical systems}
\label{sec:reversibility}
In this section we review reversible dynamical systems, restricted to what is used in this study.
For details, see Ref.~\cite{LambRoberts1998}.

\subsection{Symmetries of the three flows}

A diffeomorphism $G$ of $\TT^3$ is a \emph{symmetry} of a flow $\varphi_t$ if $G\circ\varphi_t=\varphi_t\circ G$, and a diffeomorphism $R$ is a \emph{reversing symmetry} if $R\circ\varphi_t=\varphi_{-t}\circ R$.
In general, neither definition requires $G$ or $R$ to be an involution (\textit{i.e.}, to square to the identity), but all the symmetries and reversing symmetries appearing in this paper are involutions.
Moreover, the composition of a symmetry and a reversing symmetry is again a reversing symmetry, and if the two commute, the composition is also an involution.

The three flows~\eqref{eq:redA}--\eqref{eq:redC} are all reversible, with the reversing symmetries
\begin{eqnarray}
  R_\mathrm{A}(\psi_1,\psi_2,\psi_3)&=(\pi-\psi_1,\pi-\psi_2,\pi-\psi_3),
  \nonumber\\
  R_\mathrm{B}(\psi_1,\psi_2,\psi_3)&=(\pi-\psi_1,\pi-\psi_2,-\psi_3),
  \label{eq:reversing symmetries}\\
  R_\mathrm{C}(\psi_1,\psi_2,\psi_3)&=(\pi-\psi_1,\pi-\psi_2,\pi-\psi_3).
  \nonumber
\end{eqnarray}
System~C has, in addition, the symmetry
\begin{equation}
  G(\psi_1,\psi_2,\psi_3)=(\psi_3,\psi_2,\psi_1).
  \label{eq:G}
\end{equation}
As a consequence, system~C has two reversing symmetries, $R_\mathrm{C}$ and $R'_\mathrm{C}:=G\circ R_\mathrm{C}$.

Each reversing symmetry in Eq.~\eqref{eq:reversing symmetries} preserves the corresponding Poincar\'e section~\eqref{eq:sections} and induces an involution $\check R$ on the section.
The fixed-point sets are
\begin{equation}
  \Fix(\check R_{\mathrm{A,B,C}})=\{\pi/2,3\pi/2\}^2
  \ \mbox{(four points)},\qquad
  \Fix(\cRCp)=\{u+v=\pi\}\cup\{u+v=3\pi\}.
  \label{eq:fixsets}
\end{equation}
In A and B the fixed-point set of the reversing symmetry consists of isolated points, whereas in C the fixed-point set is a one-dimensional curve.
Similarly, the symmetry $G$ induces an involution $\cG$ on the section, whose fixed-point set is $\Fix(\cG)=\{u=v\}$.
The basic relations satisfied by the Poincar\'e map $P$ and the induced involutions $\check R$ and $\cG$ are
\begin{equation}
  \check{R}\circ P \circ \check{R} = P^{-1},\quad  \cG \circ P = P \circ \cG.
\end{equation}

\subsection{Periodic orbits}
For the Poincar\'e map $P$, the stability of a periodic point $x_0$ of period $q$ is determined by the eigenvalues $\zeta_{1,2}$ of $\DP^q(x_0)$.
In particular, the determinant
\begin{equation}
  \det \DP^q(x_0)=\zeta_1\zeta_2
  \label{eq:det}
\end{equation}
quantifies the dissipation along the orbit:
$\det\DP^q=1$ corresponds to an area-preserving orbit, while $\det\DP^q\lessgtr 1$ corresponds to an attracting or repelling orbit, respectively.

Throughout this section, let $O=\{x_0,\dots,x_{q-1}\}$ be an orbit of $P$ of period $q$.
Since $\check R\circ P^n=P^{-n}\circ\check R$, the set $\check R(O)$ is also a periodic orbit of period $q$, so either $\check R(O)=O$ (an $\check R$-invariant orbit) or $\check R(O)\cap O=\varnothing$ (an $\check R$-twin orbit) holds.

Since $\det\DP^q(x_i)$ takes the same value at every point $x_i\in O$ of a periodic orbit, we write it as $\det\DP^q(O)$.
The following two propositions are used in the analysis.

\begin{prop}\label{prop:det}
(i) If $O$ is $\check R$-invariant, the multipliers satisfy $\{\zeta_1,\zeta_2\}=\{\zeta_1^{-1},\zeta_2^{-1}\}$, and $\det\DP^q(O)=1$ holds.
(ii) For any orbit,
\begin{equation}
  \det\DP^q(O)\cdot\det\DP^q(\check R(O))=1
  \label{eq:twindet}
\end{equation}
holds.
\end{prop}

\begin{prop}\label{prop:criterion}
Let $q\geq2$. $O$ is $\check R$-invariant if and only if $O$ intersects $\Fix(\check R)\cup\Fix(P\circ\check R)$. In that case, the intersection consists of exactly two points.
\end{prop}

The proofs are standard, but we include them in Appendix~\ref{app:proofs} to keep the paper self-contained.

\section{Analysis of the systems}
\label{sec:analysis}

\subsection{Slow dynamics}
\label{sec:slow dynamics}
When $k$ is small, a slow structure can be extracted from each of the three systems, and in all three cases it is Hamiltonian.
In what follows, for systems A and C we set $a=\psi_1-\psi_2$, $b=\psi_3-\psi_2$, and use $\tau=\psi_2$ as time.
For system B we set $a=\psi_1-\psi_3$, $b=\psi_2-\psi_3$, and use $\tau=\psi_3$ as time.

Setting $\varepsilon := 3k/8$ and $x:=(a,b)$, the equations take the form
$x'=\varepsilon f_1(x,\tau)+\varepsilon^2 f_2(x,\tau)+O(\varepsilon^3)$, with the right-hand side $2\pi$-periodic in $\tau$.
Applying two successive near-identity transformations~\cite{Neishtadt1984,SandersVerhulst2007} (see Appendix~\ref{app:slow dynamics} for the computation), one obtains, on the slow time $T=\varepsilon^2\tau$, an autonomous system $d z/d T=F(z)+O(\varepsilon)$ that is Hamiltonian; we refer to it as the averaged system.
The results for the three systems are as follows:
\begin{eqnarray}
  \mathrm{A}:\quad & F_\mathrm{A}=
  \left(\begin{array}{c}-1/3\\ 5/3-\cos a\end{array}\right),
  & H_\mathrm{A}(a,b)=-\frac{5a+b}{3}+\sin a;
  \label{eq:FA}\\
  \mathrm{B}:\quad & F_\mathrm{B}=
  \left(\begin{array}{c}-1+\cos(a-b)\\ -2+\cos(a-b)\end{array}\right),
  & H_\mathrm{B}(a,b)=2a-b-\sin(a-b);
  \label{eq:FB}\\
  \mathrm{C}:\quad & F_\mathrm{C}=
  \left(\begin{array}{c}-(1+\cos b)\\ -(1+\cos a)\end{array}\right),
  & H_\mathrm{C}(a,b)=g(a)-g(b),\quad g(x):=x+\sin x.
  \label{eq:FC}
\end{eqnarray}
These systems agree asymptotically with the original ones for small $\varepsilon$, but we note that at the values of $k$ where chaos arises, $\varepsilon$ is not small (for example, $\varepsilon=0.375$ at $k=1$).
We therefore use this result not as a direct approximation of the original system, but to extract the statistical properties of the rotation number.

\subsection{Rotation number}
For an orbit on the section, we define the rotation number in the $u$ direction by
\begin{align}
  \rho_u:=\lim_{n\to\infty}\frac{u_n-u_0}{2\pi n},
\end{align}
and refer to it simply as the rotation number below.
In numerical computations, the limit is replaced by a sufficiently large $n$.

In general the rotation number depends on the initial condition, but in Eq.~\eqref{eq:FA} we have $d a/d T=-1/3$, so it does not.
This property is expected to be inherited by system~A.
In Eq.~\eqref{eq:FB}, $da/dT=\cos(a-b)-1$ is not constant, but since $d(a-b)/dT=1$, the variable $a-b$ traverses the circle at constant speed on every orbit, and one can write $a(T)=a_0-T+\sin(a_0-b_0+T)-\sin(a_0-b_0)$, so the deviation from the uniform drift remains bounded.
Hence the mean drift in the $a$ direction is $-1$ independently of the orbit, and, as in system~A, the rotation number in system~B is expected to be uniform on the section.
These expectations are confirmed numerically in Section~\ref{sec:AB}.

In system~C, by contrast, the rotation number is not uniform on the section: it varies from one
invariant curve to another, and its profile across the family of curves is nonmonotonic, attaining
an extremum in the interior (Section~\ref{sec:C}).
This is analogous to the violation of the twist condition in Hamiltonian systems, the condition that no two distinct invariant curves share the same rotation number, and the invariant curve attaining the extremum corresponds to the \emph{shearless torus} of nontwist maps~\cite{delCastilloNegrete1996,Altmann2006}.
Indeed, as we confirm numerically, the rotation number attains its minimum on the shearless torus.
Furthermore, the invariant curves are expected to persist in the same manner as KAM tori, with the resonances appearing as isolated island chains (for KAM theory in reversible systems, see~\cite{Moser1962,Sevryuk1986,LambRoberts1998}).

\subsection{Resonances}

The averaged system~\eqref{eq:FC} predicts the value of $k$ at which each resonance of system~C sets in.
Each return to the section advances the slow time $T=\varepsilon^2\tau$ by $2\pi\varepsilon^2$,
so a period-$q$ orbit corresponds to a slow time $2\pi\varepsilon^2 q$.
On the shearless torus of C the period of the slow orbit is $T(\pi)$, so the condition for the
orbit to close on it is $2\pi\varepsilon^2 q=T(\pi)$.
With $b(a)$ the solution of the level equation $H_\mathrm{C}(a,b)=\pi$, we obtain
\begin{equation}
  T(\pi)=2\int_{\alpha_*}^{2\pi-\alpha_*}\frac{d a}{1+\cos b(a)}
  = 4.7505644\ldots,
  \qquad \alpha_*=g^{-1}(\pi/2).
\end{equation}
Writing $k_q$ for the value of $k$ at which the period-$q$ chain is born on the shearless torus, that is, the solution of $2\pi\varepsilon^2 q=T(\pi)$ with $\varepsilon=3k/8$, we obtain the scaling law
\begin{equation}
  \quad k_q\sqrt{q}\;\to\;C_\infty:=\frac{8}{3}\sqrt{\frac{T(\pi)}{2\pi}}=2.318736\ldots \quad (q\to\infty).
  \label{eq:kqlaw}
\end{equation}

In systems A and B the rotation number is nearly uniform on the section, so the resonances are expected to occur everywhere at once; as a result, periodic points are realized only in narrow windows of $k$ (Section~\ref{sec:AB}).
A scaling law analogous to Eq.~\eqref{eq:kqlaw} can also be derived for systems A and B, but we do not pursue it in this study.
The reasons are that locating high-period periodic points accurately is difficult in systems A and B, and that, in the range investigated, $k$ is too large for the scaling to hold.

\section{System C}
\label{sec:C}

\subsection{Coupling-strength dependence of the rotation number}
\label{sec:C-band}
\begin{figure}[thbp]
    \centering
    \includegraphics[width=0.95\linewidth]{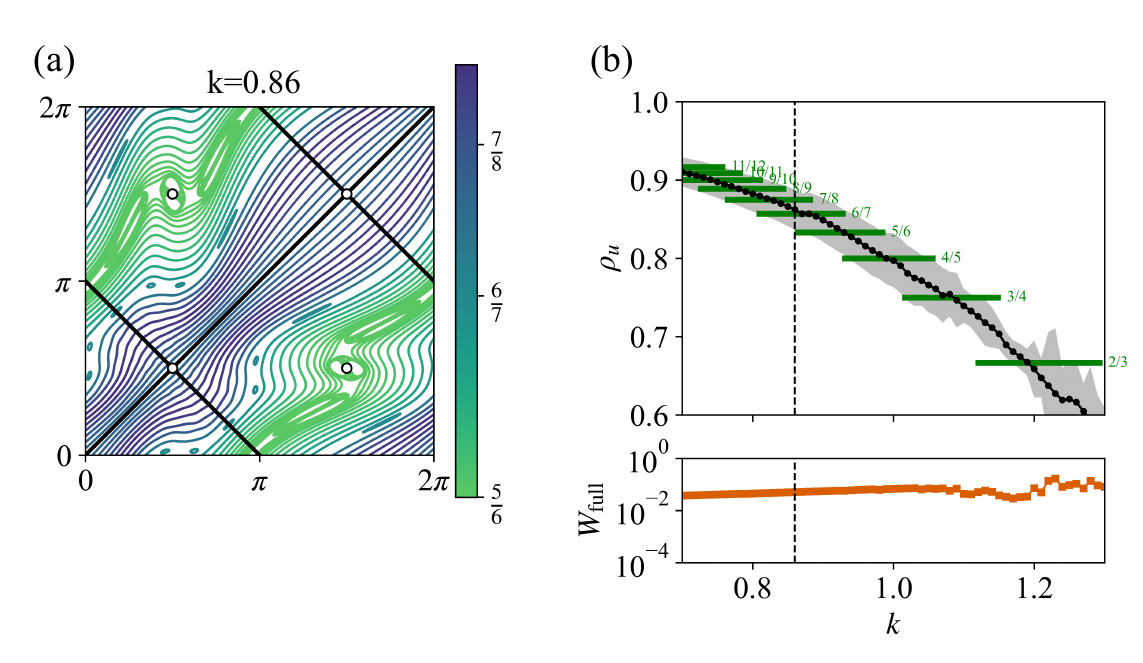}
    \caption{
        (a) Phase portrait at $k=0.86$. One hundred points are placed at equal intervals on $u+v=2\pi$, the rotation number is computed for each orbit, and the orbits are colored accordingly. The color bar indicates the rotation number. The sets $\Fix(\cG)$, $\Fix(\cRC)$, and $\Fix(\cRCp)$ are shown as the diagonal (slope $+1$), the four points (white dots), and $u+v\equiv\pi$ (slope $-1$), respectively.
        (b) Top: variation of the rotation number with $k$ in system~C. Black is the median, and the gray band is the range of the rotation number. The horizontal green bands indicate the ranges of existence of the periodic orbits with rotation number $(q-1)/q$. The vertical dashed line marks $k=0.86$, used for the plot in (a). Bottom: the range of the rotation number.}
    \label{fig:C1}
\end{figure}

To investigate the dynamics of system~C, we first examine the dependence of the rotation number on the initial condition.
We measured $\rho_u$ for initial conditions placed on a grid on the section, and computed its median together with the difference between its maximum and minimum, $W_{\mathrm{full}}(k)$ (see Appendix~\ref{app:numerics} for computational details).
In addition, for $q=3,4,\dots,11,12$ we located the periodic orbits with rotation number $\frac{q-1}{q}$, and their ranges of existence are displayed collectively in Fig.~\ref{fig:C1}.

Numerically, we confirmed that the median of the rotation number decreases monotonically as $k$ increases, and that the periodic orbits with rotation number $\frac{q-1}{q}$ are observed in order of decreasing denominator.
Moreover, Fig.~\ref{fig:C1} shows that the range of the rotation number (gray band) and the onset point $k=k_q$ of the periodic orbits agree to high accuracy for $q\ge4$.
The case $q=3$ is exceptional: the onset of the period-$3$ orbits precedes the range of $k$ in which the rotation-number band reaches $2/3$. Two explanations are conceivable. The first is that the averaging loses accuracy at such large $k$.
The second is that the breakup of the shearless torus (Section~\ref{sec:C-chaos}), which occurs at a smaller value of $k$, has left the islands around the period-$3$ orbits so small that none of the grid points used to measure the rotation number falls inside them.

\begin{table}[hbtp]
\caption{
  Coupling strengths $k_q$ at which the resonance chains $\rho_u=(q-1)/q$ are born on the shearless torus (obtained by pseudo-arclength continuation); $k_q\sqrt q$ is the quantity to be compared with the averaging prediction $C_\infty$.
  For reference, the result for $q=3$ is also listed in parentheses; it lies farthest from the asymptotic regime and is excluded from the extrapolation of $C_\infty$.}
\label{tab:kq}
\centering
\begin{tabular}{ccc@{\qquad\qquad}ccc}
\hline
$q$ & $k_q$ & $k_q\sqrt q$ & $q$ & $k_q$ & $k_q\sqrt q$ \\
\hline
 4 & 1.012393 & 2.024785 &  9 & 0.722314 & 2.166943 \\
 5 & 0.927034 & 2.072911 & 10 & 0.689386 & 2.180029 \\
 6 & 0.859491 & 2.105313 & 11 & 0.660614 & 2.191008 \\
 7 & 0.805563 & 2.131320 & 12 & 0.635187 & 2.200352 \\
 8 & 0.760509 & 2.151045 & 3 & (1.116455) & (1.933757) \\
\hline
\end{tabular}
\end{table}

To test the prediction~\eqref{eq:kqlaw}, we fitted the values of $k_q\sqrt q$ in Table~\ref{tab:kq} for $q=4,\dots,12$ by least squares as a polynomial in $1/q$, and took the value at $1/q=0$ as an extrapolated estimate of $C_\infty$.
For degrees $1,\dots,5$ this gives
\begin{align*}
    2.285,\qquad 2.308,\qquad 2.318,\qquad 2.292,\qquad 2.420.
\end{align*}
The residuals of the degree-$1$ fit still show a systematic sign pattern, so the curvature of $k_q\sqrt q$ in $1/q$ is resolved by the data; from degree $4$ onward, on the other hand, the extrapolated value scatters, indicating that the extrapolation has become unstable.
Adopting the degree-$2$ and degree-$3$ values and taking their difference as a measure of the uncertainty, we find
\begin{equation}
  C_\infty^{\mathrm{num}} = 2.318 \pm 0.011,
\end{equation}
which agrees with the predicted value $C_\infty=2.3187$ to within the uncertainty, that is, to
$0.5\%$.
The point $q=3$ was excluded from the fit because it lies farthest from the asymptotic regime and the expansion in $1/q$ is expected to converge slowly.

\subsection{Quasi-conservative behavior and its breakdown}
\label{sec:C-qconserv}
\begin{figure}[thbp]
    \centering
    \includegraphics[width=0.85\linewidth]{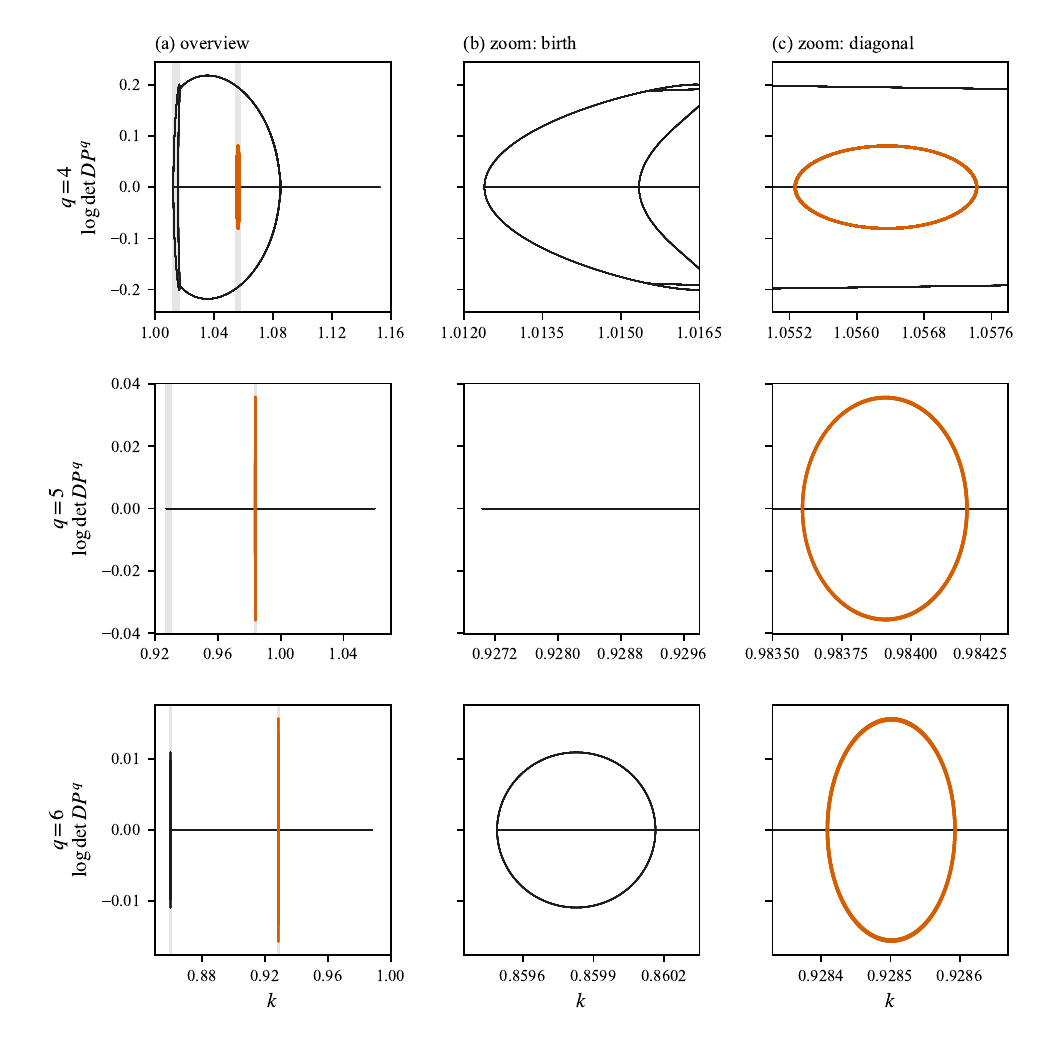}
    \caption{
        $k$-dependence of $\det\DP^{q}$ for the periodic orbits with $q=4,5,6$ (from top to bottom).
        Black: orbits off the diagonal $\Fix(\cG)$; orange: orbits on $\Fix(\cG)$.
        Left column: overview (the gray band indicates the range magnified in the right two columns). Middle column: magnification near the birth of the chain.
        Right column: magnification of the diagonal event. The vertical axis is shared within each row.
        For $q=6$ (even), $\det\ne1$ occurs only in two isolated windows, the birth window and the diagonal window;
        for $q=5$ (odd), $\det=1$ is maintained exactly throughout the birth window (middle row, middle column), and the breaking is confined to the diagonal event.
        For $q=4$ (even), the birth window widens to $\Delta k\simeq7.3\times10^{-2}$, contains the diagonal event (orange) in its interior,
        and additional bifurcations appear at $k\simeq1.0153$ and $1.0155$ (top row, middle column).}
    \label{fig:C2}
\end{figure}

A second characteristic feature of this system is its quasi-conservative behavior, which has also been reported in previous studies~\cite{Topaj2002,Altmann2006,Gonchenko2017}.
As described in Section~\ref{sec:reversibility}, it is explained by invariance under $\cRCp$: an $\cRCp$-invariant $q$-periodic orbit satisfies $\det\DP^{q}=1$ exactly, and for a pair of $\cRCp$-twin orbits the two values of $\det\DP^q$ are $J$ and $1/J$.
The breaking of conservativity therefore does not occur everywhere, but is confined to isolated windows of $k$ in which orbits that are not $\cRCp$-invariant appear.
It occurs at two kinds of location: on the shearless torus immediately after the birth of a periodic orbit, and on the diagonal $\Fix(\cG)$.
The former occurs for even $q$, the latter for every $q$ (Fig.~\ref{fig:C2}).
Below we explain these in turn.

We call the two off-diagonal points $(u,v)=(\pi/2,3\pi/2),(3\pi/2,\pi/2)$ of $\Fix(\cRC)$ the \textit{indicator points}~\cite{Shinohara1997,Shinohara1998}.
In the coordinates of the averaged system~\eqref{eq:FC}, these two points correspond to $(a,b)=(\pi,0),(0,\pi)$ and lie on $H_\mathrm{C}=\pi$.

\begin{figure}[thbp]
    \centering
    \includegraphics[width=0.95\linewidth]{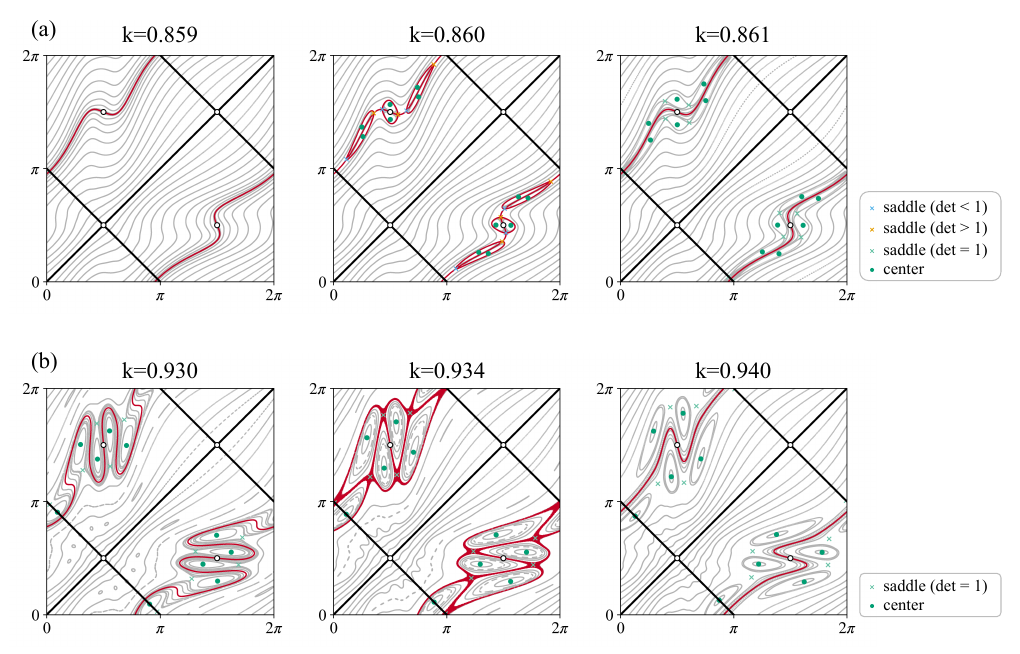}
  \caption{
  Even--odd difference in the birth scenarios of resonance chains on the shearless torus.
  Gray: orbits on the section; black lines: $\Fix(\cG)$ (diagonal) and $\Fix(\cRCp)$ (antidiagonal);
  white circles: the four points of $\Fix(\cRC)$ (the two off-diagonal ones are the indicator points).
  Red: orbits started from the indicator points; when an invariant curve exists, these orbits fill it densely.
  Green circles: elliptic periodic points; green $\times$: conservative saddles ($\det=1$);
  cyan/orange $\times$: nonconservative saddle pairs with $\det=J,1/J$.
  (a) Even ($q=6$) scenario.
  Left ($k=0.859$): the shearless torus just before birth ($k<k_{6}$).
  Center ($k=0.860$): inside the window. The chain is born at the indicator points in the form of two elliptic chains facing each other, and the torus survives as a resonant circle on which the saddles lie.
  The red orbits trace the separatrices of the resonant circle and of the two elliptic chains, and the indicator points remain on a separatrix.
  Right ($k=0.861$): past the window edge at $k=0.8602$, where the saddles collide and $\det=1$ is restored.
  (b) Odd ($q=5$) scenario.
  Left ($k=0.930$): inside the window, before reconnection. The chains are born on the two sides
  of the torus, shifted by half a period, with the elliptic points of one facing the saddles of
  the other, and the torus survives as a nonmonotone invariant curve winding around the islands
  (a meander).
  Center ($k=0.934$): separatrix reconnection. The red orbits no longer fill a curve but spread
  over a thin layer along the separatrices of the two chains.
  Right ($k=0.940$): past the reconnection window, where the chains have separated.}
    \label{fig:C3}
\end{figure}

We first analyze the breaking of conservativity on the shearless torus immediately after the birth of a periodic orbit (see Fig.~\ref{fig:C3}(a)).
A periodic orbit having no point on the diagonal can be $\cG$-invariant only if $q$ is even.
If $\cG(O)=O$, there is an $m$ with $\cG x_0=x_{m}$, and $\cG^2=\mathrm{id}$ gives $2m\equiv0\pmod q$.
If $q$ is odd, then $m=0$, which means that the orbit lies on $\Fix(\cG)$, that is, on the diagonal.
If $q$ is even, besides $m=0$ there is the possibility $m=q/2$ (a half-period shift), and in the latter case the orbit can exist off the diagonal.
Numerically, the degenerate orbit at birth is observed to pass through the indicator points (Fig.~\ref{fig:C3}(a)); in that case the orbit is $\cG$-invariant: since the indicator points are exchanged by $\cG$, the set $\cG(O)$ shares a point with $O$, and hence $\cG(O)=O$.

The birth of even-$q$ periodic orbits fits into the framework of the symmetry-breaking bifurcations analyzed by Gonchenko \textit{et al.}\ in this system~\cite{Gonchenko2017}.
Setting $W:=\cG\circ P^{q/2}$, we have $W^2=P^q$, and the half-period shift gives $Wx_j=\cG x_{j+q/2}=x_j$, \textit{i.e.}, every point of the chain is a fixed point of $W$.
Since $\cG$ is a reflection, $\det\mathrm{D}W=-\det\DP^{q/2}<0$, \textit{i.e.}, $W$ is orientation-reversing.
Moreover, since $\cG$ and $\cRC$ commute, $\cRC\circ W\circ\cRC=W^{-1}$, \textit{i.e.}, $W$ is $\cRC$-reversible.
The multipliers of a symmetric fixed point of an orientation-reversing reversible map are restricted to $\{+1,-1\}$, because the spectrum is closed under reciprocals and $\det<0$.
When the degenerate orbit at birth passes through the indicator points ($\subset\Fix(\cRC)$), that point is a symmetric fixed point of $W$ with multipliers $\{+1,-1\}$; consequently (the eigenvalues being distinct, $\mathrm{D}W$ is diagonalizable) $\DP^q=(\mathrm{D}W)^2=I$ holds exactly.
Under the nondegeneracy conditions of the corresponding normal form, the reversible unfolding of this degeneracy is a bifurcation of $0\to4$ type, which creates four families of orbits simultaneously in place of the two created by a fold, and admits two possible configurations of the resulting orbits immediately after the bifurcation~\cite{Lerman2012,Gonchenko2017}.
Gonchenko \textit{et al.}\ identified this mechanism for low-period orbits using the square root of $P^{q}$ supplied by a time-shift symmetry; $W$ provides its counterpart for all even-$q$ chains.
Combined with the parity rule above, this explains the types observed in the range examined: the even-$q$ births follow the $0\to4$ scenario, while the odd-$q$ births are ordinary conservative saddle-center bifurcations.
Their period-$11$ chain, whose type they could not determine, is the $q=6$ chain here (the chain periods in their labelling equal $2q-1$, consistently for all the chains they identified); its birth passes through the indicator points and exhibits the asymmetric pair (see below), which settles its type as $0\to4$.

We describe how the breaking manifests itself inside the birth window for $q=6$ (Fig.~\ref{fig:C2}, bottom row).
The $0\to4$ bifurcation creates two $\cRCp$-invariant elliptic chains and an asymmetric saddle pair with $\det=J,1/J$; it is the latter that accounts for the deviation of $\det$ from $1$.
The interval of $k$ in which $|\det-1|\ne0$ lies immediately after the birth and has width $\Delta k=6.7\times10^{-4}$.
Its two ends are the values of $k$ at which the degenerate orbit passes through a $\Fix(\cRC)$ or $\Fix(P\circ\cRC)$: at one end through the indicator points, at the other through the corresponding two points of $\Fix(P\circ\cRC)$.
At both ends $\det=1$ is restored exactly (Fig.~\ref{fig:C2}, bottom row, middle column).

For the smallest case $q=4$ ($\varepsilon=3k_{4}/8=0.380$), this perturbative picture breaks down.
The birth window widens to $\Delta k\simeq7\times10^{-2}$, two orders of magnitude larger than for $q=6$, and contains the diagonal event described below.
Furthermore, additional bifurcations occur inside the window.
At $k\simeq1.0153$ a second degenerate orbit appears, which passes through both indicator points; the argument based on $W$ above then gives $\cG$-invariance and $\DP^{4}=I$, and a conservative elliptic pair is created.
At $k\simeq1.0155$, a pair of saddle-node bifurcations exchanged by $\cRCp$ occurs simultaneously: one creates two orbits that share $\det\approx0.82866$ at the bifurcation point, and the other creates their $\cRCp$-twins with $\det\approx1/0.82866$ (Fig.~\ref{fig:C2}, top row).
For this reason, Table~\ref{tab:det} is restricted to $q\geq5$.

By contrast, odd-$q$ chains off the diagonal cannot be $\cG$-invariant and appear as pairs exchanged by $\cG$.
The two members of a pair are born at exactly the same $k$ by an ordinary conservative saddle-center bifurcation (the $0\to2$ type of Gonchenko \textit{et al.}), and both the elliptic and the saddle chains are $\cRCp$-invariant and satisfy $\det=1$ exactly.
Indeed, for the odd cases $q=5,7,9,11$, the value of $|\det-1|$ in the birth window remained at the numerical floor ($10^{-8}$) (Fig.~\ref{fig:C2}, middle row, middle column).
This even--odd rule is consistent with their case-by-case results: the $0\to4$ type for their period-$7$ chain ($q=4$ here) and the $0\to2$ type for their period-$9$ chain ($q=5$ here).

This even--odd difference is consistent with the standard phenomenology of nontwist systems---resonances with even denominators undergo the island-chain collision scenario on the shearless torus, while resonances with odd denominators undergo a scenario involving separatrix reconnection and meanders~\cite{Wurm2005,Altmann2006}---and can be verified directly in Fig.~\ref{fig:C3}.
The two scenarios are distinguished by the configuration of the chains at birth: for even $q$, a $\cG$-invariant chain is born through the indicator points, while for odd $q$, a $\cG$-pair of chains is born on the two sides of the torus, shifted by half a period.
The latter subsequently undergoes separatrix reconnection in a narrow $k$ window ($k\simeq0.934$ for $q=5$).
Between birth and reconnection, the shearless torus survives as a nonmonotone invariant curve winding around the islands (a meander); at $k\simeq0.934$ orbits started from the indicator points spread over a thin layer along the separatrices of the two chains, and beyond this window the chains separate (Fig.~\ref{fig:C3}(b)).

The second breaking occurs on the diagonal $\Fix(\cG)$: for every $q$, a reciprocal pair with $\det\ne1$ is born there at a value $k_{\mathrm{diag}}>k_q$, from an orbit with a doubly degenerate eigenvalue $+1$. The pair has $\det\ne1$ only inside a narrow window and degenerates again at the window edge, where $\det=1$ is restored (Fig.~\ref{fig:C2}, right column).
The width of the window decreases monotonically from $6\times10^{-4}$ for $q=5$ to $7\times10^{-7}$ for $q=12$.
The breaking of conservativity occurs only at these two places---this event and the even-$q$ birth windows---and elsewhere, $\det=1$ holds to numerical precision.
The $\delta_{\mathrm{diag}}$ decreases monotonically with $q$ by slightly more than two orders of magnitude between $q=5$ and $q=12$ (Table~\ref{tab:det}).
In particular, at odd-$q$ births, $|\det-1|$ remains below $10^{-8}$, \textit{i.e.}, at the numerical floor, and no breaking of conservativity is detected.
This is a direct consequence of the fact that $\cG$-invariant chains are restricted to even $q$.
Gonchenko \textit{et al.}\ conjectured that conservativity-breaking bifurcations exist for arbitrarily small $\varepsilon$~\cite{Gonchenko2017}.
Their conjecture concerns the births, which in our labelling are the even-$q$ events, and our results support it: the breaking is present at every even $q$ examined, up to $q=12$.
We find a breaking of the same kind on the diagonal, which occurs for every $q$, both even and odd.

\begin{table}[hbtp]
\caption{Magnitude of the breaking of conservativity ($q\geq5$; for $q=4$ see Fig.~\ref{fig:C2}).
$\delta_{\mathrm{birth}}$ is $\max|\det\DP^{q}-1|$ over the birth window of the chain, $k\in[k_{q},k_{q}+10^{-2}]$.
$k_{\mathrm{diag}}$ is the $k$ at which a reciprocal pair with $\det\ne1$ appears on the diagonal $\Fix(\cG)$, and $\delta_{\mathrm{diag}}$ is $\max|\det\DP^{q}-1|$ over the window until that pair disappears. $<10^{-8}$ means that the value remains at the numerical floor; for odd $q$, no breaking of conservativity at birth is detected.}
\label{tab:det}
\centering
\begin{tabular}{cccc@{\qquad\qquad}cccc}
\hline
$q$ & $\delta_{\mathrm{birth}}$ & $k_{\mathrm{diag}}$ & $\delta_{\mathrm{diag}}$ &
$q$ & $\delta_{\mathrm{birth}}$ & $k_{\mathrm{diag}}$ & $\delta_{\mathrm{diag}}$ \\
\hline
 5 & $<10^{-8}$         & 0.9836 & $3.7\times10^{-2}$ &
 9 & $<10^{-8}$         & 0.8162 & $1.5\times10^{-3}$ \\
 6 & $1.1\times10^{-2}$ & 0.9284 & $1.6\times10^{-2}$ &
10 & $1.7\times10^{-5}$ & 0.7893 & $7.0\times10^{-4}$ \\
 7 & $<10^{-8}$         & 0.8841 & $7.0\times10^{-3}$ &
11 & $<10^{-8}$         & 0.7657 & $3.4\times10^{-4}$ \\
 8 & $4.5\times10^{-4}$ & 0.8474 & $3.2\times10^{-3}$ &
12 & $6.9\times10^{-7}$ & 0.7448 & $1.7\times10^{-4}$ \\
\hline
\end{tabular}
\end{table}

\subsection{Onset of chaos}
\label{sec:C-chaos}
\begin{figure}[thbp]
    \centering
    \includegraphics[width=0.95\linewidth]{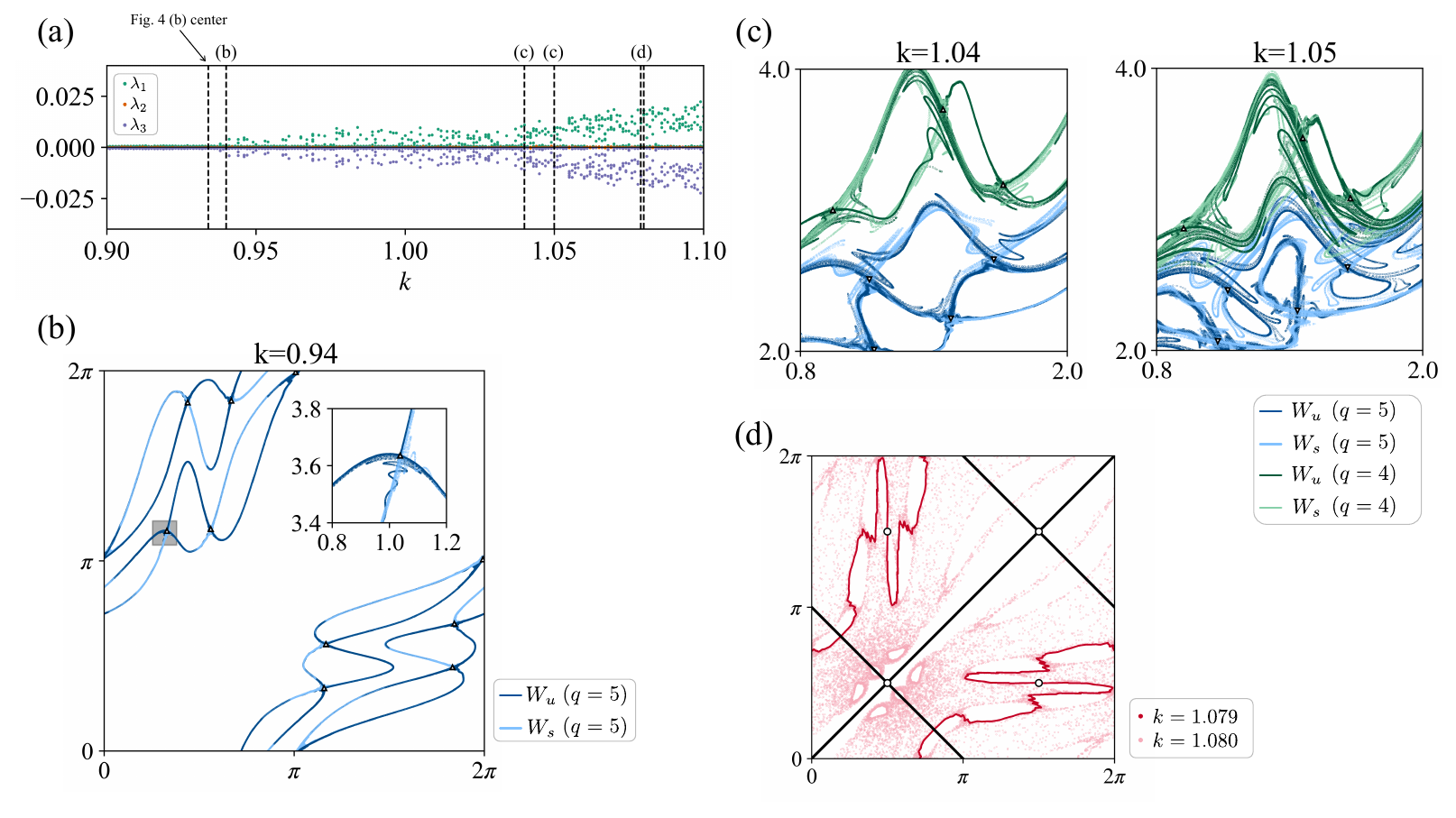}
    \caption{
    Onset of chaos in system C.
    (a) $k$-dependence of the Lyapunov spectrum $(\lambda_{1},\lambda_{2},\lambda_{3})$ of the flow.
    Values for an ensemble of random initial conditions are shown as dots.
    $\lambda_{2}\simeq0$ is the trivial exponent, and $\lambda_{1}\approx-\lambda_{3}$ reflects the reversibility.
    The vertical dashed lines mark the structural events: from left to right, the separatrix reconnection of the $q=5$ pair ($k=0.934$), $k=0.94$ of (b), $k=1.04$ and $1.05$ of (c), and $k=1.079,\,1.080$ of (d).
    (b) $k=0.94$: the unstable manifold $W_{u}$ (dark blue) and the stable manifold $W_{s}$ (light blue) of the $q=5$ saddle (black dots).
    The magnification of the gray rectangle (inset) shows transverse homoclinic intersections of $W_{u}$ and $W_{s}$.
    (c) $k=1.04$ (left) and $k=1.05$ (right): invariant manifolds of $q=5$ (blue tones) and $q=4$ (green tones). At $k=1.04$ the layers of the two resonances are separated, but at $k=1.05$ they mix into a single chaotic sea.
    (d) Breakup of the shearless torus. At $k=1.079$ (dark) the orbits started from the indicator points fill a curve, but at $k=1.080$ (light) they scatter two-dimensionally.
    Black lines: $\Fix(\cG)$ and $\Fix(\cRCp)$; white circles: the four points of $\Fix(\cRC)$.
    }
    \label{fig:C4}
\end{figure}

Finally, we describe the onset of chaos (Fig.~\ref{fig:C4}).
At the reconnection of the $q=5$ pair ($k\simeq0.934$, Fig.~\ref{fig:C3}(b), center), the layer filled by the orbits started from the indicator points is still thin, and $\lambda_1$ is indistinguishable from the numerical floor.
By $k=0.94$ the homoclinic tangle of the $q=5$ saddle has grown (Fig.~\ref{fig:C4}(b)), and $\lambda_{1}$ becomes clearly positive for some initial conditions (Fig.~\ref{fig:C4}(a)).
Over an interval of $k$ thereafter, chaos remains localized: chaotic and nonchaotic orbits coexist, depending on whether the initial condition lies in this layer.
At $k\simeq1.04$--$1.05$ the invariant manifolds of the $q=5$ saddles begin to intersect those of the $q=4$ saddles transversally.
The resulting transport routes connect the $q=5$ layer and the $q=4$ layer into a single chaotic sea (Fig.~\ref{fig:C4}(c)).
The $q=5$ chains themselves annihilate pairwise at $k\simeq1.05$--$1.06$, but since the layers have already merged, the chaotic sea persists, now organized around the $q=4$ resonance.
Neither the magnitude of $\lambda_{1}$ nor the fraction of chaotic initial conditions shows any signature of this merging; both continue to increase smoothly (Fig.~\ref{fig:C4}(a)).
The shearless torus persists after the merging as a transport barrier, and breaks up between $k=1.079$ and $1.080$ (Fig.~\ref{fig:C4}(d)).
The breakup leaves no signature in $\lambda_{1}$ either; only the transport changes.
In this system, therefore, the intensity of chaos is determined by the growth of the tangles, and the globalization of transport by the breakup of the barrier, independently of each other.
The diagonal $\Fix(\cG)$ is an invariant rotational circle for all $k$, so transport on the section can never cross it; ``globalization'' here means that transport becomes unrestricted inside the annulus bounded by the diagonal.
Moreover, this breakup occurs inside the nonconservative birth window of the $q=4$ resonance ($k\in[1.012,1.085]$), so periodic orbits with $\det\DP^{q}\ne1$ are embedded in the chaotic sea.

\section{System A and System B}
\label{sec:AB}
Despite their different graph structures, systems A and B have section dynamics that closely resemble each other.
The reason is that both the behavior of the twist and the dimension of the fixed-point set coincide between the two systems.
First, since the twist vanishes identically in both systems (Section~\ref{sec:slow dynamics}), the averaged system assigns the same rotation number to every orbit, so resonances do not occur on particular invariant curves but arise in relatively narrow windows of $k$ where the rotation-number band crosses a rational value.
This contrasts with the picture for system~C seen in Section~\ref{sec:C}.
Second, by Proposition~\ref{prop:criterion}, an $\check{R}$-invariant orbit must pass through one of finitely many points, so $\check{R}$-invariant periodic orbits are exceptional, and periodic orbits appear as $\check{R}$-twins (with the product of their Jacobians equal to $1$).
In this section we verify these two points by observations in both systems.

\subsection{Coupling-strength dependence of the rotation number}
\label{sec:AB-band}

\begin{figure}[thbp]
    \centering
    \includegraphics[width=0.95\linewidth]{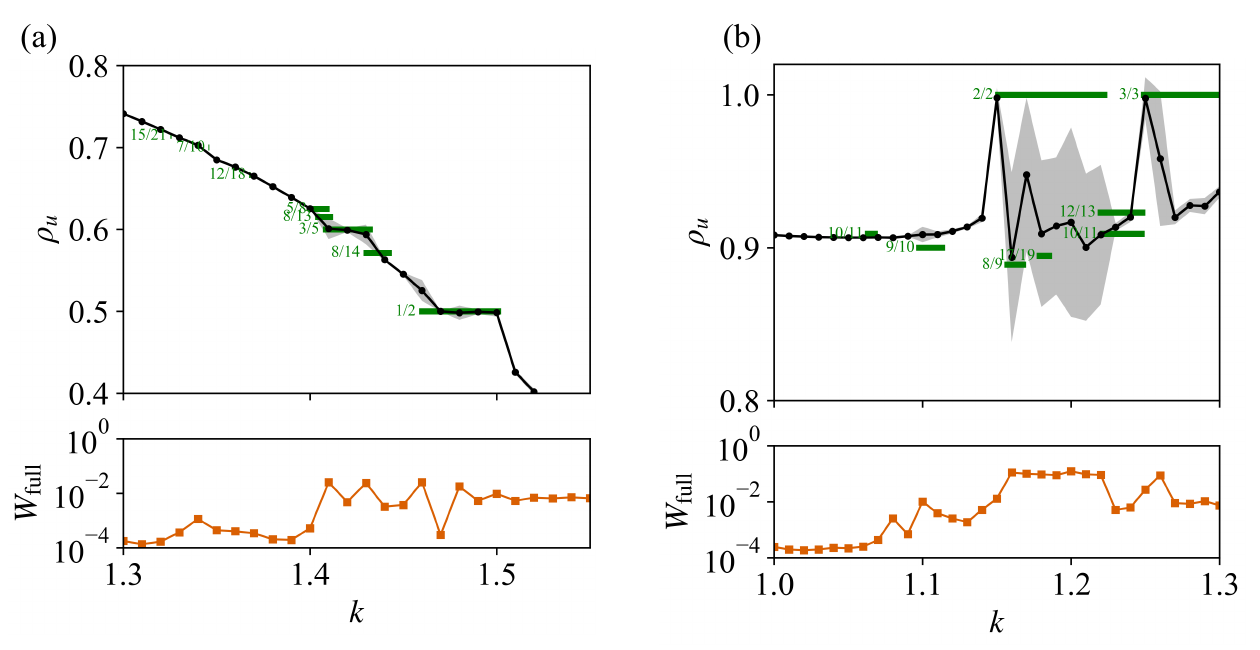}
    \caption{
        (a) Top: variation of the rotation number with $k$ in system~A. Black is the median, and the gray band is the range of the rotation number $W_{\mathrm{full}}(k)$. The horizontal green bands indicate the ranges of existence of the periodic orbits with rotation number $p/q$. Bottom: the range of the rotation number.
        (b) Top: results for system~B, as in (a).}
    \label{fig:AB1}
\end{figure}

Figure~\ref{fig:AB1} shows the profiles of the rotation number at values of $k$ before and after the onset of chaos.
In system A, the median of the rotation number decreases monotonically, while the spread of the rotation number over initial points on the section, $W_{\mathrm{full}}(k)$, remains of order $10^{-4}$.
This is the counterpart of the exact vanishing of the twist in the averaged system~\eqref{eq:FA}.
For $k\ge1.45844$, the entire band is absorbed into the $1{:}2$ resonance ($\rho_u=1/2$).

The band of system~B undergoes the same smooth sweep at low $k$, but, unlike in A, the sweep is not monotone over the range shown. For example, the band crosses $\rho_u=10/11$ twice, at $k\approx1.061$ and $k\approx1.219$.
As $k$ increases, periodic orbits with various periods appear.
Apart from a brief interval in which the $q=2$ orbit attracts all sampled initial conditions (Fig.~\ref{fig:AB1}), none of them has a global basin of attraction, and the rotation number varies widely with the initial point.

\subsection{Bifurcation patterns in resonance windows}
\label{sec:AB-windows}

\begin{figure}[thbp]
    \centering
    \includegraphics[width=0.95\linewidth]{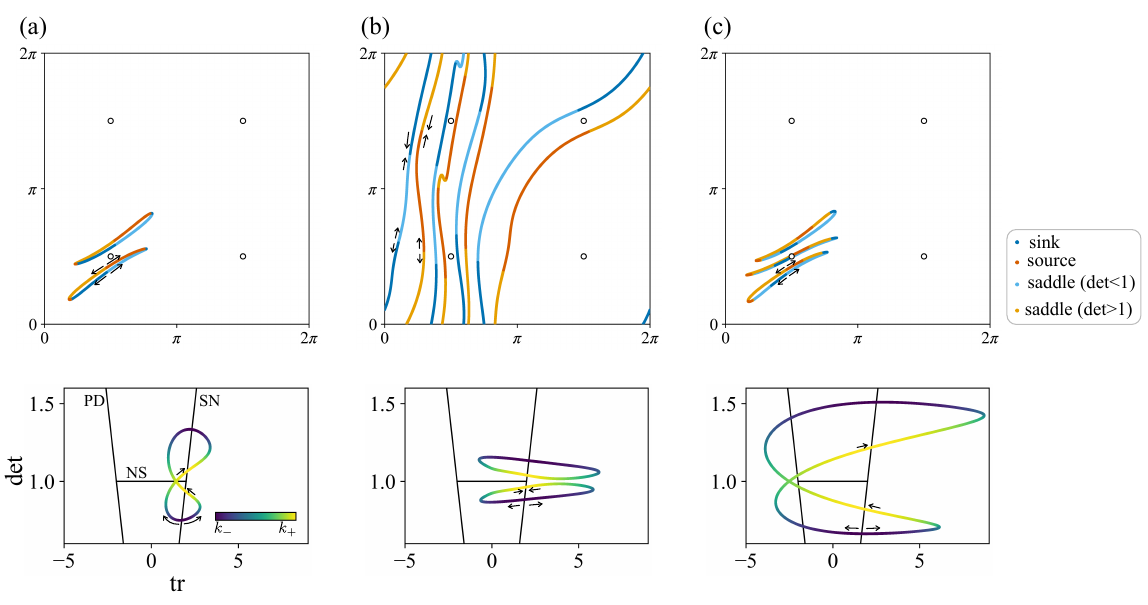}
    \caption{
      Paths, stability, and bifurcations of the periodic points.
      Top row: paths of the periodic points on the Poincar\'{e} section as $k$ is varied.
      The colors indicate the type of the fixed point.
      White dots mark $\Fix(\cRA)$ and $\Fix(\cRB)$.
      As $k$ increases, the periodic points move in the direction of the arrows.
      Bottom row: visualization of stability and bifurcations via the trace (tr) and determinant (det) of the Jacobian matrix.
      The three line segments mark the loci of saddle-node bifurcations ($\det=\tr-1$), Naimark--Sacker bifurcations ($\det=1,\ -2<\tr<2$), and period-doubling bifurcations ($\det=-\tr-1$), respectively.
      As $k$ increases, the periodic points move in the direction of the arrows.
      (a) system B, $q=2$.
      (b) system A, $q=5$.
      (c) system B, $q=3$.}
    \label{fig:AB2}
\end{figure}

In all cases examined by pseudo-arclength continuation, the windows share a common structure.
Each branch begins and ends at a fold, the folds occur simultaneously in twins, and the values of $\det\DP^q$ at the fold points form reciprocal pairs.
This is a consequence of the reversibility.
Since $\check R$ preserves the defining equation $P_k^q(x)=x$ of the continuation, it preserves its solution set---a one-dimensional manifold in $(x,k)$ space---and maps a branch $Z$ either to another branch $\check R(Z)$ or to $Z$ itself.
Since $\check R$ preserves $k$ pointwise, folds (extrema of $k$ along a branch) occur in pairs at the same $k$ on $Z$ and $\check R(Z)$, and the product of $\det\DP^q$ at corresponding points is $1$ by Proposition~\ref{prop:det}(ii).
In the $(\tr,\det)$ plane of Fig.~\ref{fig:AB2}, twin orbits are represented by points related by $(\tr,\det)\mapsto(\tr/\det,\,1/\det)$, since their multipliers are mutually reciprocal (see the proof of Proposition~\ref{prop:det}).
The three bifurcation lines $\det=\tr-1$, $\det=1$, and $\det=-\tr-1$ are each invariant under this map, so whenever a branch undergoes one of these bifurcations, its twin undergoes the same bifurcation at the same $k$.
When $\check R(Z)=Z$, the branch is invariant under this transformation.
That is, at both ends of each window, an attracting pair (a sink and a saddle with $\det<1$) and a repelling pair (a source and a saddle with $\det>1$) appear simultaneously, and disappear simultaneously.
Moreover, no branch was observed to pass through the fixed-point sets $\Fix(\cRA)$ or $\Fix(\cRB)$.

By contrast, the course of events within the windows differs substantially. In Fig.~\ref{fig:AB2} we describe three representative windows. They differ qualitatively in how the first sink--source pair disappears.

(a) The first pattern is represented by the $q=2$ window of system B.
After the periodic points are created by a saddle-node bifurcation, the sink and the source undergo exactly one simultaneous Naimark--Sacker bifurcation, and then disappear by a saddle-node bifurcation on $\det=\tr-1$.
The sink and the source lie on the same closed curve, and the paths (Fig.~\ref{fig:AB2}, top row) split into $q$ contractible loops.
Besides $q=2$, this pattern occurs in the windows $q=8$ and $q=21$ of system A and in the first passage of system B through $\rho_u=10/11$.

(b) The second pattern is represented by the $q=5$ window of system A.
The branch undergoes no bifurcations other than the saddle-node bifurcations at creation and disappearance.
The sink and the source lie on different closed curves, and the paths have nontrivial homology.
Besides $q=5$, this pattern occurs in the windows $q=2$, $10$ and $18$ of system A and in the window $q=9$ of system B.

(c) The third pattern is represented by the $q=3$ window of system B.
After the saddle-node bifurcation, the branch undergoes a period-doubling bifurcation, and the sink and the source simultaneously become saddles.
In this pattern the period doublings form a cascade, producing branches with $q=3\times2,\,3\times2^2,\,3\times2^3,\dots$.
Besides $q=3$, this pattern occurs in the windows $q=13$ and $q=14$ of system A, in the windows $q=10$, $13$ and $19$ of system B, and in the second passage of system B through $\rho_u=10/11$.

\subsection{Birth and death of invariant closed curves}
\label{sec:AB-circle}

\begin{figure}[thbp]
    \centering
    \includegraphics[width=0.95\linewidth]{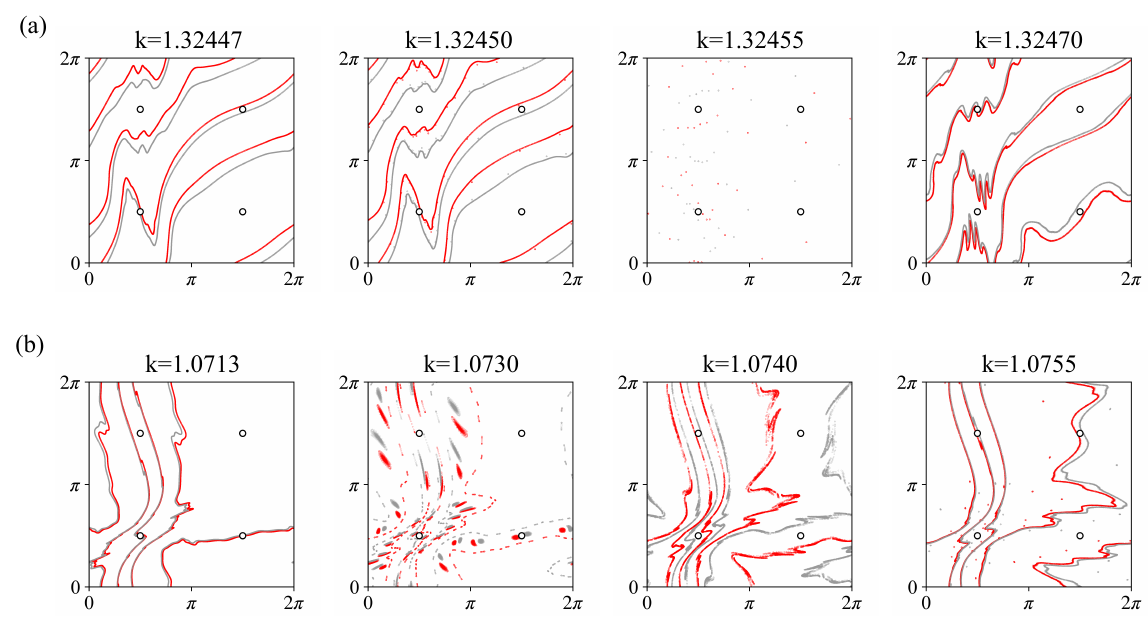}
    \caption{
      Creation of the invariant circles and the resonances encountered during their existence.
      In each panel, orbits (red) are started from the four points of $\Fix(\check R)$ as initial conditions, and their $\check R$-partners are plotted in gray. $\Fix(\check R)$ is shown as four white dots.
      (a) system A; from left to right, $k=1.32447$ (just after the birth of the invariant circles), $k=1.32450$ (the invariant circles and the $q=57$ periodic orbit outside them), $k=1.32455$ (a $q=39$ periodic orbit on the invariant circles), $k=1.32470$ (just before the disappearance of the invariant circles).
      (b) system B; from left to right, $k=1.0713$ (just after the birth of the invariant circles), $k=1.0730$ (a $q=107$ periodic orbit on the invariant circles and a $q=32$ periodic orbit outside them), $k=1.0740$ (wrinkled invariant circles), $k=1.0755$ (just before the disappearance of the invariant circles; the $q=32$ periodic orbit).}
    \label{fig:AB3}
\end{figure}

Reversibility imposes the same twin structure on rotational invariant closed curves as on periodic orbits.
Let $C$ be a rotational invariant closed curve. From $\check R\circ P\circ\check R=P^{-1}$, the set $\check R(C)$ is also a rotational invariant closed curve, and the dynamics on it is conjugate to the time reversal of the dynamics on $C$.
Hence if $C$ is attracting, then $\check R(C)$ is repelling (the sign of the normal Lyapunov exponent is reversed); in particular, if $\check R(C)=C$, then $C$ is neutral.
It follows that an attracting invariant circle cannot be $\check R$-invariant, and at generic $k$ it is accompanied by a repelling twin $\check R(C)$.
Moreover, when $\check R(C)=C$, the map $\check R|_C$ conjugates $P|_C$ to $(P|_C)^{-1}$, so if $\check R|_C$ preserved the orientation of the circle, the rotation number would have to satisfy $\rho\equiv-\rho\pmod 1$.
Since the rotation number of the circles under consideration is neither $0$ nor $1/2$, the map $\check R|_C$ is an orientation-reversing involution, and it has exactly two fixed points.
These fixed points belong to $\Fix(\check R)$, so an $\check R$-invariant circle passes through exactly two points of $\Fix(\check R)$.
It follows that the creation and annihilation of a twin pair of attracting and repelling circles can occur only at a value of $k$ at which the two merge to form an $\check R$-invariant circle passing through two points of $\Fix(\check R)$.

In both systems, the invariant circles are observed at values of $k$ just before chaos becomes manifest.
In system A, a pair of invariant circles is born at $k\approx1.32447$ through $(\pi/2,\pi/2),(3\pi/2,3\pi/2)$ (Fig.~\ref{fig:AB3}(a), leftmost).
These circles then persist for a relatively long interval, during which they coexist with a $q=57$ stable periodic orbit at $k\approx1.32450$ (Fig.~\ref{fig:AB3}(a), second from left) or lock to a $q=39$ stable periodic orbit on the circles (Fig.~\ref{fig:AB3}(a), third from left).
These circles then disappear at $k\approx1.3247$--$1.3248$ through $(3\pi/2,\pi/2),(\pi/2,3\pi/2)$ (Fig.~\ref{fig:AB3}(a), rightmost).

The same happens in system B, with a different pair of points: the pair of invariant circles is born at $k\approx1.07129$ through $(\pi/2,\pi/2),(3\pi/2,\pi/2)$ (Fig.~\ref{fig:AB3}(b), leftmost), and at $k=1.073$ it locks to the resonance $q=107$ on the curve while coexisting with a $q=32$ stable periodic orbit off the curve (Fig.~\ref{fig:AB3}(b), second from left).
Subsequently, wrinkled invariant circles are observed at $k=1.074$ (Fig.~\ref{fig:AB3}(b), third from left; cf.\ the torus-breakdown scenarios of Ref.~\cite{Afraimovich1991}), but they do not break up, and the circles eventually disappear at $k\approx1.0755$--$1.0760$ through $(\pi/2,3\pi/2),(3\pi/2,3\pi/2)$.

\subsection{Onset of chaos}
\label{sec:AB-chaos}

In this section we observe the invariant manifolds near the values of $k$ where $\lambda_1$ becomes clearly positive, noting their relation to the nearby invariant circles.

\begin{figure}[thbp]
    \centering
    \includegraphics[width=0.95\linewidth]{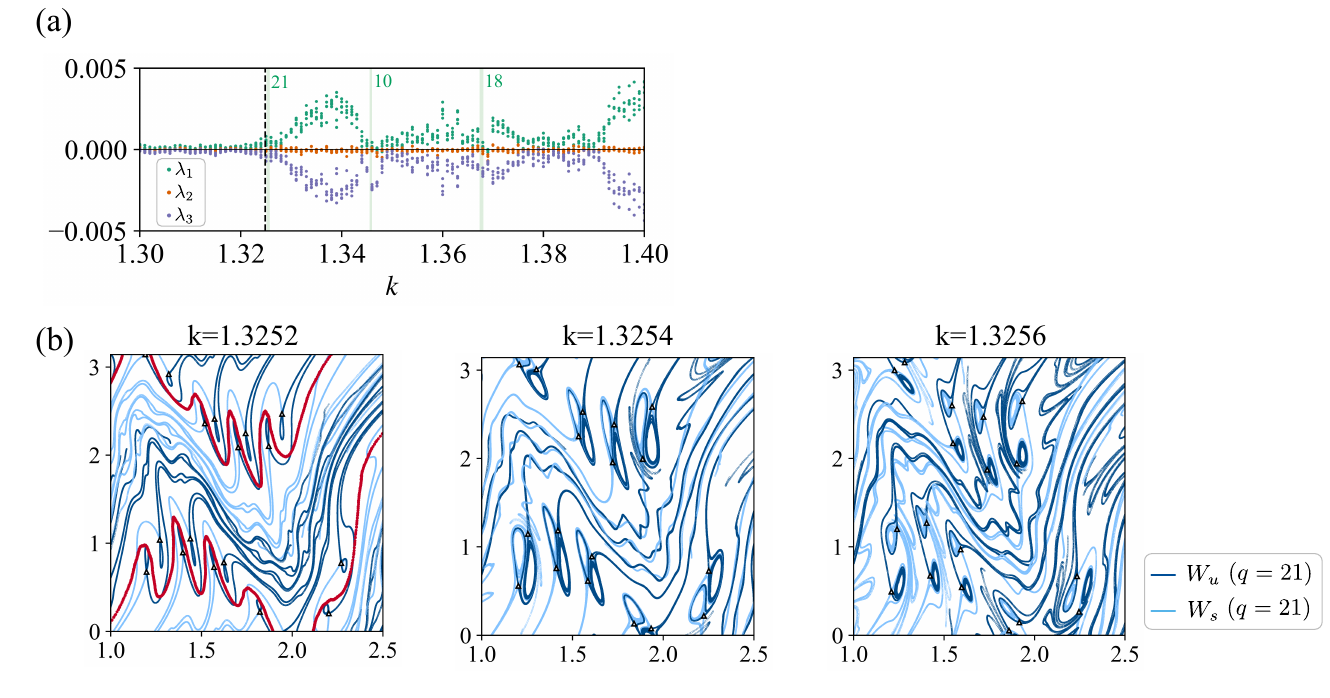}
    \caption{
      Onset of chaos in system A.
      (a) Lyapunov spectrum near the onset of chaos (a magnification of part of Fig.~\ref{fig:LS}).
      The dashed line marks $k=1.3249$ (just after the disappearance of the invariant circles).
      The very narrow green bands indicate the ranges of existence of periodic points.
      (b) The $q=21$ periodic saddles (triangles) on the section and their invariant manifolds (dark blue: unstable manifolds, light blue: stable manifolds).
      From left to right, $k=1.3252$, $k=1.3254$, $k=1.3256$.
      In the leftmost panel, the invariant circles at $k=1.3247$ (red) are overlaid, suggesting that the shape of the invariant circles is inherited by the invariant manifolds.}
    \label{fig:AB4}
\end{figure}

In system A, chaos becomes clearly observable around $k=1.325$. Our numerical observations in that neighborhood are as follows.
Immediately after the disappearance of the pair of closed curves ($k\gtrsim1.3249$), a $q=21$ periodic orbit is born by a saddle-node bifurcation at $k\approx1.32515$, near their ghost (the region occupied by the pair of closed curves just before their disappearance).
As seen in Fig.~\ref{fig:AB4}(b), left, the invariant manifolds of these orbits closely resemble the shape of the invariant circles just before the collision, although parts of them intersect transversally.
As $k$ increases slightly, a complicated global bifurcation rearranges the unstable manifolds, reorganizing the transport routes (Fig.~\ref{fig:AB4}(b)).
Moreover, the $q=21$ stable periodic orbit is enclosed by the invariant manifolds emanating from the saddles, so its basin is small.
Taken together, these observations indicate that the conditions for pronounced chaos are satisfied.

The observed $\lambda_1$ increases from $k\approx1.325$ without a discontinuity, and continues to grow after the $q=21$ window closes at $k=1.32579$.
The spectrum maintains $\lambda_2\approx0$ and $\lambda_1\approx-\lambda_3$, reflecting the reversibility.
With the creation of new invariant circles and a $q=10$ periodic orbit ($k\approx1.345$), $\lambda_1$ returns to $\approx0$. The same happens with the creation of a $q=18$ periodic orbit ($k\approx1.367$).

\begin{figure}[thbp]
    \centering
    \includegraphics[width=0.95\linewidth]{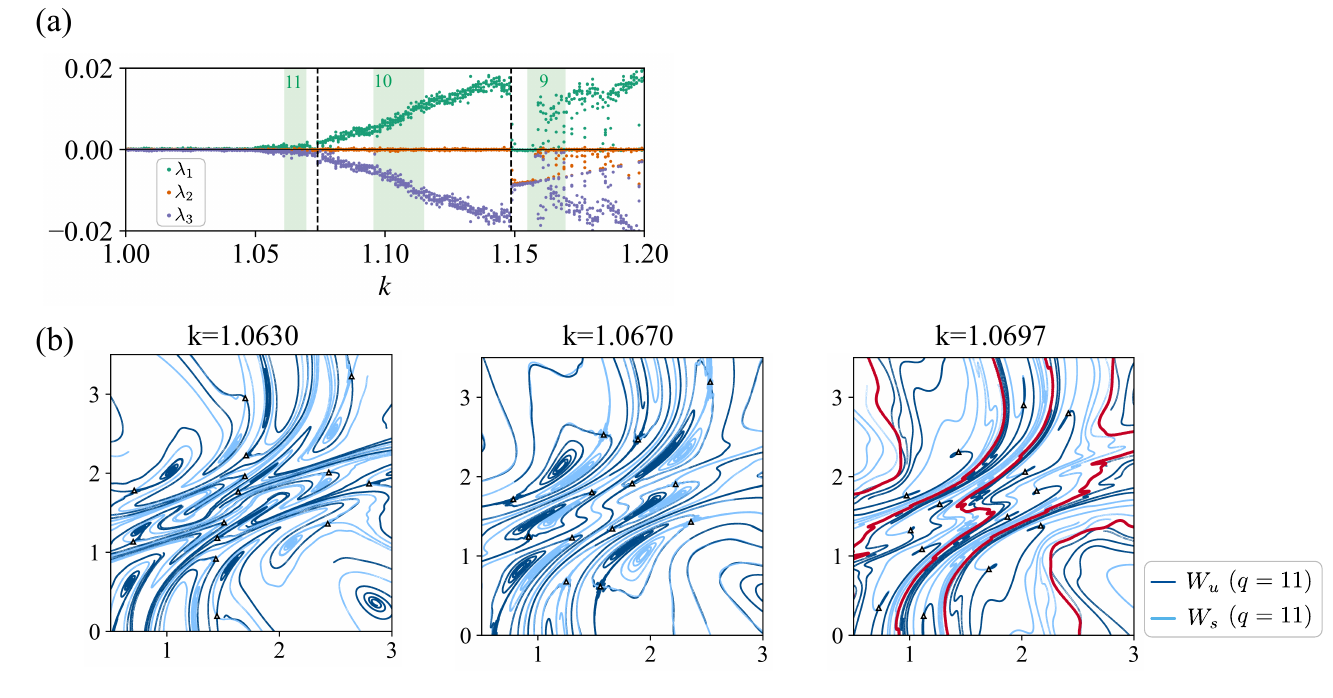}
    \caption{
      Onset of chaos in system B.
      (a) Lyapunov spectrum near the onset of chaos (a magnification of part of Fig.~\ref{fig:LS}).
      The dashed lines mark $k=1.074$ (the onset of prominent chaos; wrinkled invariant circles, cf.~Fig.~\ref{fig:AB3}(b)) and $k=1.14865$ (the onset point of the $q=2$ periodic orbit).
      The green bands indicate the ranges of existence of periodic points.
      (b) The $q=11$ periodic saddles (triangles) on the section and their invariant manifolds (dark blue: unstable manifolds, light blue: stable manifolds).
      From left to right, $k=1.0630$, $k=1.0670$, $k=1.0697$.
      In the panel for $k=1.0697$, the invariant circles at $k=1.0713$ (red) are overlaid, suggesting that the shape of the invariant manifolds is inherited by the invariant circles.
      }
    \label{fig:AB5}
\end{figure}

In system B, chaos becomes prominent in the region $k>1.074$ (Fig.~\ref{fig:AB5}(a)).
As seen in Fig.~\ref{fig:AB3}(b), wrinkled invariant circles are observed at this value of $k$.
Moreover, just before these invariant circles are created, $q=11$ periodic points exist, and here too a similarity in shape between the invariant manifolds and the circles is suggested (Fig.~\ref{fig:AB5}(b), right).

These invariant circles disappear shortly thereafter, and $\lambda_1$ then grows monotonically over a range of $k$.
During this growth, a $q=10$ periodic orbit appears at $k=1.09552$, but its basin of attraction is narrow and its effect on $\lambda_1$ is small.
As $k$ increases further, the dynamics is captured by a $q=2$ periodic orbit, and a region with $\lambda_1=0$ appears.
Immediately after the creation of this orbit, its basin is global, but with the appearance of a $q=9$ periodic orbit ($k\approx1.15492$) the basin shrinks, and most orbits become chaotic.

\section{Discussion}
\label{sec:discussion}

\subsection{Relation to previous work and contributions of this study}
The Topaj--Pikovsky system, that is, system C of this paper, has so far been studied in isolation.
The reversibility of the phase-difference system and its quasi-conservative behavior were established by Topaj and Pikovsky~\cite{Topaj2002}, its character as a nontwist system and the role of the shearless torus by Altmann \textit{et al.}~\cite{Altmann2006}, and the mixed dynamics and the bifurcation theory of conservativity breaking by Gonchenko \textit{et al.}~\cite{Gonchenko2017}.
The first contribution of this study is to place this system within a family of coupling graphs sharing the same frequency configuration.
Of the three chaotic systems, systems A and B are introduced in this study, and their phenomenology---the orbit-independent rotation-number band, the narrow resonance windows and the bifurcation patterns inside them, and the twin pairs of invariant closed curves whose creation and annihilation are constrained to $\Fix(\check R)$---is reported here for the first time.
Through this comparison, the conservative-type behavior of the Topaj--Pikovsky system is identified not as a peculiarity of this particular model, but as a consequence of two indicators: (i) the dimension of the fixed-point set of the reversing symmetry on the section, and (ii) the behavior of the twist of the averaged system.
Indeed, A and B, which differ as graphs, share these two indicators and exhibit nearly identical section dynamics, while A and C, which are both chains, differ in the indicators and exhibit different dynamics.

Indicator (i) originates in the symmetry of the graph. System C has the one-dimensional fixed-point set $\mathrm{Fix}(\check R'_{\mathrm C})$ because of the additional reversing symmetry $R'_{\mathrm C}=G\circ R_{\mathrm C}$, which exists because the graph automorphism $i\mapsto 5-i$ is compatible with the reversal of the natural frequencies, $\omega_{5-i}=-\omega_i$.
The chain $4{-}1{-}2{-}3$ of A and the star of B admit no automorphism with this property, so the reversing symmetries are only $R_{\mathrm A}$ and $R_{\mathrm B}$, and the fixed-point sets remain isolated points.
In other words, in the systems studied, the realization of the conservative-type route coincides with a discrete condition: the existence or nonexistence of a graph automorphism compatible with the reversal of the natural frequencies.

For system C itself, this study adds the following points to the previous work.
The first is the even--odd rule for conservativity breaking.
Gonchenko \textit{et al.}~\cite{Gonchenko2017} identified the birth types of their period-$1$, $3$, $5$, $7$ and $9$ chains, and could not determine the type of their period-$11$ chain because of the smallness of the elliptic regions.
Using the square root $W$ supplied by the graph symmetry, this study provides a selection rule valid for all $q$---off the diagonal, only even-$q$ chains can be $\cG$-invariant, and whenever the degenerate orbit at birth passes through the indicator points, $\DP^q=I$ holds exactly---which explains the bifurcation types observed in the range examined and settles the type of their period-$11$ chain ($q=6$ here).
The second is the diagonal windows.
The creation of a reciprocal pair on $\Fix(\cG)$ itself appears in their work for the lowest-period case: an attractor--repeller pair born on the symmetry lines for the fixed points of their Poincar\'e map. Our contribution is to show that this diagonal mechanism operates along the entire resonance family accumulating on the shearless torus: an isolated diagonal window appears for every $q$ examined, even and odd alike (Table~\ref{tab:det}).
The third is quantification.
We extended the catalogue of resonance onset points to $q=12$ to test the validity of the scaling law $k_q\sqrt q\to C_\infty$, and showed that the magnitude of the conservativity breaking decreases rapidly with $q$.
For their conjecture that conservativity-breaking bifurcations exist for arbitrarily small $\varepsilon$, this provides quantitative support: the breaking at the even-$q$ births is present at every even $q$ examined, up to $q=12$, while the diagonal windows provide breaking for every $q$, odd $q$ included.

\subsection{Precedence of topological chaos}
In this paper we have not attempted to identify the onset point of topological chaos, and have instead reported the values of $k$ at which $\lambda_1$ becomes clearly positive.
However, tangles of the invariant manifolds of periodic saddles are observed in all three systems at values of $k$ where $\lambda_1$ is still small for most initial conditions.
In system C, the $q=5$ saddle exhibits a tangle at $k=0.94$, where $\lambda_1$ is only beginning to be resolved for some initial conditions (Fig.~\ref{fig:C4}(b)).
In system B, the $q=11$ saddle exhibits a tangle below $k\approx1.074$, the onset of observable chaos (Fig.~\ref{fig:AB5}).
In system A, the $q=21$ saddle exhibits a tangle at $k=1.3252$, immediately above the onset of observable chaos (Fig.~\ref{fig:AB4}).
A transverse homoclinic intersection implies the existence of a horseshoe, that is, topological chaos~\cite{Katok1980}; but the splitting of separatrices can be exponentially small near an integrable limit~\cite{Gelfreich1999}, and as long as it is small, its contribution to the measure of the chaotic set is small and is not visible in finite-time Lyapunov exponents.
From these observations---in particular those for systems C and B, where the tangles precede the onset of observable chaos---we conjecture that in all three systems, topological chaos is already present at values of $k$ well below the onset of observable chaos.
A promising way to verify this conjecture is a computer-assisted proof of the existence of transverse homoclinic points by validated numerics.

\subsection{Range of validity of the averaging}
The expansion of Section~\ref{sec:slow dynamics} is asymptotic, and at the values of $k$ where chaos arises, $\varepsilon=3k/8$ is not small. 
Nevertheless, the resonance scaling constant $C_\infty$ of C is reproduced to an accuracy of 0.5\%, and a remnant of the exact vanishing of the twist in A and B is also observed at finite $k$: the spread of the rotation number remains $W_{\mathrm{full}}\sim10^{-4}$ up to $k\approx1.4$ in A and up to $k\approx1.06$ in B (Fig.~\ref{fig:AB1}).
Properties of the averaged system such as the Hamiltonian structure and the behavior of the twist appear to persist beyond the formal range of applicability of the expansion.
On the other hand, the higher-order terms of the averaging, which were not used in this paper, differ from system to system (Appendix~\ref{app:slow dynamics}).
Relating them quantitatively to the widths of the resonance windows of A and B, and to the observation that the onset of observable chaos occurs at successively higher $k$ in the order C, B, A, remains a subject for future work.

\subsection{Open problems}
\label{sec:open}
This study is based on numerical evidence, and several basic problems remain.
First, the well-definedness of the Poincar\'e map (that every orbit returns to the section) has been verified only numerically.
Second, the onset point of topological chaos, discussed above, remains to be identified.
Third, it is an open problem to what extent the classification by the two indicators remains valid for graphs with four or more edges, for non-equally-spaced frequency configurations, and for larger $N$.
In particular, since the condition of a graph automorphism compatible with the reversal of the natural frequencies carries over unchanged to general $N$, it is worth testing as a condition for the existence of the conservative-type route.

\section{Conclusion}
\label{sec:conclusion}
We have investigated the four-oscillator Kuramoto model with equally spaced natural frequencies for all ten connected graphs with three edges. Three of the ten systems exhibit pronounced chaos; of these, systems A and B are introduced in this study, and system C is the Topaj--Pikovsky system. All three reduced flows are reversible, and their dynamics fall into two classes according to two indicators: the dimension of the fixed-point set of the reversing symmetry on the section, and the behavior of the twist of the averaged system.

A first group of results consists of exact consequences of reversibility and the graph symmetry. Periodic orbits invariant under a reversing symmetry satisfy $\det\DP^q=1$, while non-invariant orbits come in twin pairs with reciprocal Jacobians. Off the diagonal, a $\cG$-invariant chain must have even $q$, and whenever the degenerate orbit at birth passes through the indicator points, $\DP^q=I$ holds exactly. Twin pairs of invariant circles can be created and annihilated only on $\check R$-invariant neutral circles passing through points of $\Fix(\check R)$.

A second group consists of predictions of the averaged system, confirmed numerically. In A and B the twist vanishes identically, so the rotation number is predicted to be independent of the orbit; the observed spread remains of order $10^{-4}$ over the smooth part of the band. In C the twist vanishes only on the shearless curve, and the onset points of the resonance chains obey the scaling law $k_q\sqrt q\to C_\infty$, reproduced numerically to $0.5\%$.

The remaining results are numerical findings. In C, a conservative-type route to chaos is realized: the $\cRCp$-invariant chains maintain area preservation, the resonances are organized on the shearless torus as in nontwist systems, and the breaking of area preservation is confined to the birth windows of the even-denominator resonances and to the diagonal windows, with magnitudes decreasing rapidly with $q$. In A and B, periodic orbits and invariant closed curves appear, at generic parameters, in twin pairs, resonances are confined to narrow windows of $k$ whose internal structure falls into several bifurcation patterns, and near the onset of observable chaos the creation and annihilation of twin pairs of closed curves permitted by the constraint above are in fact observed.

The fact that A and B, which differ as graphs, exhibit nearly identical dynamics, while A and C, which are similar as graphs, exhibit different dynamics, indicates that, in the three systems studied, the influence of the coupling graph on chaos in the few-degree-of-freedom Kuramoto model is captured by the two indicators above. In particular, the conservative-type behavior of the Topaj--Pikovsky system coincides with a discrete condition: the existence of a graph automorphism compatible with the frequency configuration; to what extent this classification extends beyond these systems is an open problem (Section~\ref{sec:open}).

\funding{This work was supported by MEXT KAKENHI Grant Numbers JP26H00477 and JP25H01474, JSPS KAKENHI Grant Numbers JP24H00723, JP26H02349, and JP25K22831, and JST BOOST Grant Number JPMJBS2407.}

\appendix

\section{Lyapunov spectra for all graphs}
\label{app:LS}

\begin{figure}[thbp]
    \centering
    \includegraphics[width=0.95\linewidth]{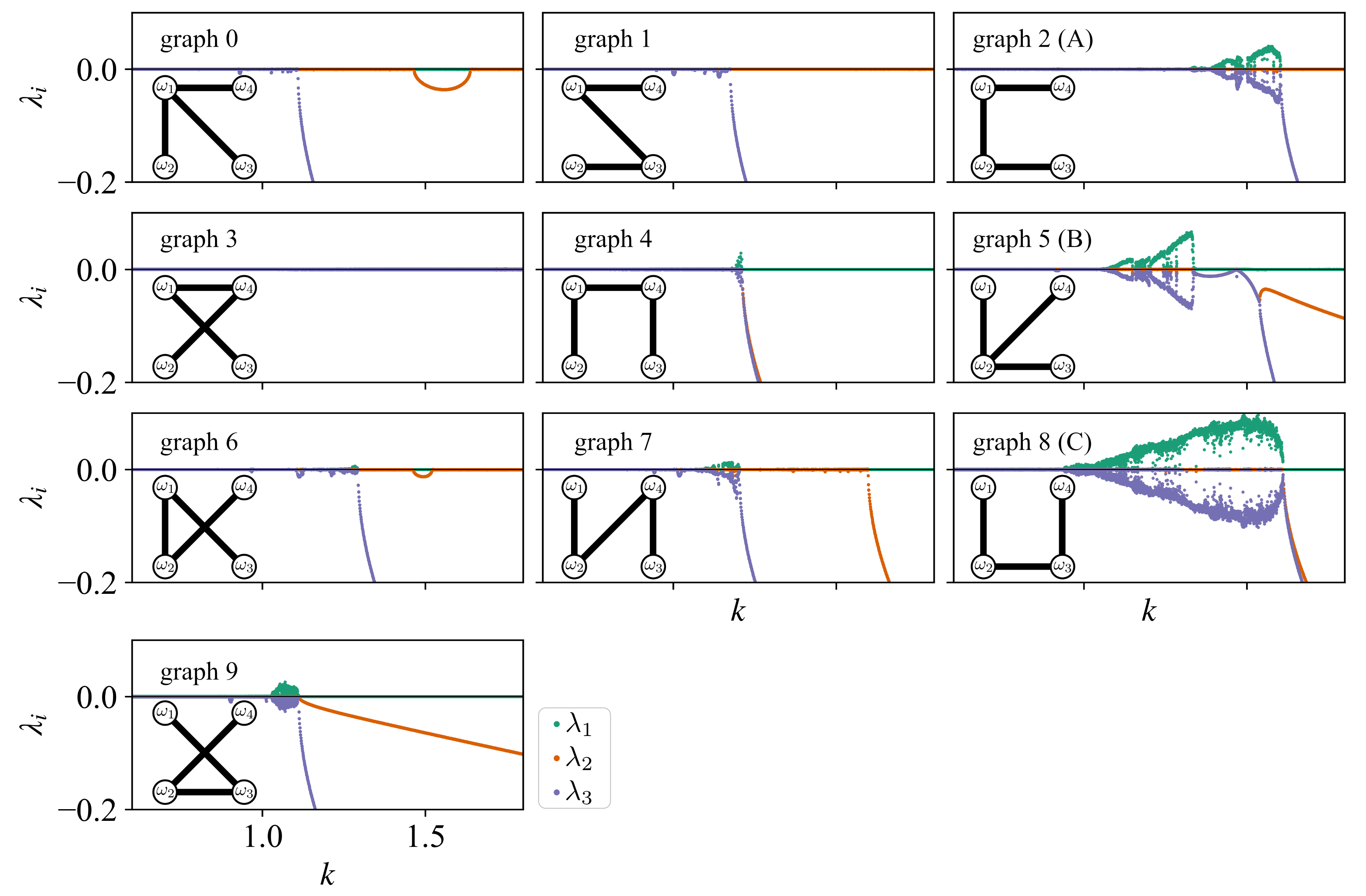}
    \caption{Lyapunov spectra for all ten graphs.
    For each $k$, the values for five random initial conditions are plotted as dots.
    The arrangement of the panels corresponds to Fig.~\ref{fig:LS}(a); the three panels in the rightmost column are, from top to bottom,
    systems A, B, and C.}
    \label{fig:LS_all}
\end{figure}

Figure~\ref{fig:LS_all} shows the Lyapunov spectra for all ten graphs (see Appendix~\ref{app:numerics} for the computational conditions).
For every graph, at least one Lyapunov exponent is zero.
This is the trivial exponent in the flow direction, and the fact that $\lambda_1\approx-\lambda_3$ holds for all graphs reflects the reversibility.
Note also that even on regular orbits, $\lambda_1$ is not exactly $0$ and appears as a small positive value (up to ${\approx}6\times10^{-4}$) due to finite-time effects. In what follows, $\lambda_1$ is regarded as clearly positive when it exceeds $10^{-3}$.

To quantify the selection of the three systems, we computed two measures for each graph:
$\max|\lambda_1|$ (the maximum over all $k$ and initial conditions) and
the number of trajectories with $\lambda_1>10^{-3}$ (Table~\ref{tab:LS_all}).
The counts are taken over all $6005$ trajectories ($1201$ values of $k$, $5$ initial conditions each).
The value $\max|\lambda_1|\approx6\times10^{-4}$ for graphs 0 and 1, which show no chaos, provides an empirical value of the numerical floor of the finite-time computation, and the threshold $10^{-3}$ is chosen above this floor.
By either measure, the top three are systems A, B, and C; in particular, in the number of trajectories the third largest value exceeds the fourth (graph 7, 302 trajectories) by more than a factor of three.
These three systems are the ones analyzed in this study.

\begin{table}[hbtp]
\caption{$\max|\lambda_1|$ for the ten graphs, and the number of trajectories with
$\lambda_1>10^{-3}$ (out of a total of $6005$ trajectories: $1201$ values of $k$, $5$ initial conditions each). The numbering corresponds to Fig.~\ref{fig:LS_all}.}
\label{tab:LS_all}
\centering
\begin{tabular}{ccc@{\qquad}ccc}
\hline
Graph & $\max|\lambda_1|$ & Count & Graph & $\max|\lambda_1|$ & Count \\
\hline
0 & $5.6\times10^{-4}$ & 0 & 5 (B) & $6.6\times10^{-2}$ & 1161 \\
1 & $6.2\times10^{-4}$ & 0 & 6 & $6.0\times10^{-3}$ & 105 \\
2 (A) & $4.1\times10^{-2}$ & 1015 & 7 & $1.3\times10^{-2}$ & 302 \\
3 & $1.1\times10^{-3}$ & 1 & 8 (C) & $9.6\times10^{-2}$ & 2520 \\
4 & $2.9\times10^{-2}$ & 27 & 9 & $2.6\times10^{-2}$ & 245 \\
\hline
\end{tabular}
\end{table}

\section{Proofs}
\label{app:proofs}

\begin{proof}[Proof of Proposition~\ref{prop:det}]
From $\check R\circ P\circ\check R=P^{-1}$ we obtain $\check R\circ P^q\circ\check R=P^{-q}$.
Differentiating this at $x\in O$ gives
$\mathrm{D}\check R\,\DP^q(x)\,\mathrm{D}\check R=(\DP^q)^{-1}(\check Rx)$,
so the spectra of $\DP^q$ on $O$ and on $\check R(O)$ are mutually reciprocal; in particular
$\det\DP^q(O)\cdot\det\DP^q(\check R(O))=1$, which is (ii).
When $\check R(O)=O$, all points of $O$ have conjugate $\DP^q$ by the chain rule, so the spectrum coincides with the set of its own reciprocals: either $\zeta_2=\zeta_1^{-1}$ or $\zeta_1,\zeta_2\in\{\pm1\}$.
Since $P$ is the Poincar\'e map of a flow and preserves orientation, $\det\DP^q>0$, which excludes $\{\zeta_1,\zeta_2\}=\{+1,-1\}$; in the remaining cases $\det\DP^q=\zeta_1\zeta_2=1$.
\end{proof}

\begin{proof}[Proof of Proposition~\ref{prop:criterion}]
If $x_j\in\Fix(\check R)$, then $\check Rx_j=x_j$ and $\check Rx_i=x_{2j-i}$ for all $i$, so $\check R(O)=O$. The case of $\Fix(P\circ \check R)$ is analogous.
Conversely, if $\check R(O)=O$, then $\check Rx_0=x_m$ for some $m$, and hence $\check Rx_j=x_{m-j}$.
The point $x_j$ belongs to $\Fix(\check R)$ if and only if $x_{m-j}=x_j$, that is, $2j\equiv m\pmod q$, and to $\Fix(P\circ \check R)$ if and only if $2j\equiv m+1\pmod q$.
The two congruences together have exactly two solutions $j$ modulo $q$ (how the two points are distributed between the two sets depends on the parities of $q$ and $m$).
\end{proof}

\section{Averaging}
\label{app:slow dynamics}

We outline the reduction for system C. The procedure is the same for A and B.
Setting $a=\psi_1-\psi_2$, $b=\psi_3-\psi_2$, $\tau=\psi_2$, and $x=(a,b)$, Eq.~\eqref{eq:redC} becomes
\begin{equation}
  \frac{d x}{d\tau}
  =\varepsilon f_1(x,\tau)+\varepsilon^2 f_2(x,\tau)+O(\varepsilon^3),
  \qquad \varepsilon=\frac{3k}{8},
\end{equation}
where $f_1=(v_a,v_b)$ and $f_2=(-v_aD,-v_bD)$, with
$D=\sin(a+\tau)-2\sin\tau+\sin(b+\tau)$,
$v_a=-3\sin(a+\tau)+3\sin\tau-\sin(b+\tau)$,
$v_b=-\sin(a+\tau)+3\sin\tau-3\sin(b+\tau)$.
The near-identity transformation $x=y+\varepsilon u_1(y,\tau)$ (with $\partial u_1/\partial\tau=f_1-\langle f_1\rangle$, where $\langle\cdot\rangle$ denotes the average over $\tau$ and $\langle f_1\rangle\equiv0$) eliminates the first order, and after the subsequent transformation $y=z+\varepsilon^2u_2(z,\tau)$ there remains
\begin{equation}
  \frac{d z}{d\tau}=\varepsilon^2 F(z)+O(\varepsilon^3),
  \qquad
  F=\Big\langle \frac{\partial f_1}{\partial x}\Big|_z u_1
  + f_2\Big\rangle.
\end{equation}
Evaluating this yields \eqref{eq:FC}. The slow time is $T=\varepsilon^2\tau$.
To embed objects obtained in the slow variables back into the section, one uses $u_1$ at $\tau=3\pi/2$, namely
$u_1|_{3\pi/2}=(3\sin a+\sin b,\ \sin a+3\sin b)$. For example, the shearless torus is expressed as
\begin{equation}
  S_0=\Big\{(\psi_1,\psi_3)=\big(a+\varepsilon(3\sin a+\sin b)
  +\tfrac{3\pi}{2},\
  b+\varepsilon(\sin a+3\sin b)+\tfrac{3\pi}{2}\big)\ :\
  g(a)-g(b)=\pi\Big\}.
\end{equation}
For system A, the same two-step transformation yields \eqref{eq:FA}. Note that the third harmonic $\sin(3\tau+a+b)$ of $f_1$, which arises from the closure condition of the chain, is odd under $\tau\mapsto\tau+\pi$ and therefore preserves the antisymmetry used below.
In system B, $f_1$ contains the second harmonic $\sin(2\tau+b)$, so that $f_1(\tau+\pi)\neq-f_1(\tau)$.
The odd-order terms of the expansion vanish for A and C because $f_1(\tau+\pi)=-f_1(\tau)$ and $D(\tau+\pi)=-D(\tau)$ (with the corresponding $D$ for A) make $(\tau,\varepsilon)\mapsto(\tau+\pi,-\varepsilon)$ a symmetry of the expansion.

\section{Overview of the numerical methods}
\label{app:numerics}

\paragraph{Integration of the flow and the return map.}
Orbits and the variational equations were integrated with an eighth-order Runge--Kutta method (DOP853, relative and absolute tolerances $10^{-10}$).
The Poincar\'e map $P$ was computed by event detection of section crossings.

\paragraph{Rotation number.}
Starting from a uniform $16\times16$ grid on the section, we collected, in lifted coordinates, $N_{\mathrm{ret}}=4000$ return points for each initial condition, and estimated $\rho_u$ by the endpoint difference $(u_{N_{\mathrm{ret}}}-u_0)/(2\pi N_{\mathrm{ret}})$.
For orbits with irrational rotation number, the oscillation of the conjugacy to a rigid rotation remains bounded, so the error is at most of order $0.5/N_{\mathrm{ret}}$.

\paragraph{Search and classification of periodic orbits.}
Points of period $q$ were found by Newton's method applied to $P^q(x)-x$ (acceptance residual $<10^{-7}$), seeded by a grid on the section; their minimal period was identified by iterating $P$, and duplicates were removed orbit-wise using the distance on the torus.
No threshold was used in the symmetry classification: a representative point of the orbit was mapped by the reversing symmetry, Newton's method was applied anew, and the orbit was classified as $\check R$-invariant or twin according to whether the same orbit was recovered.

\paragraph{Continuation.}
Branches were traced by the pseudo-arclength method in $(x,k)$ space (adaptive step $ds\in[10^{-5},2\times10^{-2}]$).
Twin branches were not traced independently but generated algebraically by applying the reversing symmetry to every point of a branch.
Bifurcation events were detected as sign changes, along the branch, of $1-\tr+\det$ (eigenvalue $+1$), $1+\tr+\det$ (eigenvalue $-1$), $\det-1$ (with the sign of the discriminant distinguishing Naimark--Sacker crossings from real-eigenvalue crossings), and $\tr^2-4\det$ (transition between real and complex eigenvalues), and the bifurcation value of $k$ was estimated by linear interpolation.

\paragraph{Invariant manifolds.}
A small segment along the unstable (stable) eigendirection of the saddle (length $\sim10^{-6}$, $24$ points) was used as the seed and grown by iterating $P^{q}$ ($P^{-q}$).
Whenever the gap between adjacent images exceeded $2\times10^{-2}$, a midpoint was inserted on the preimage segment and mapped again.

\paragraph{Lyapunov spectra.}
After a transient of $3\times10^{3}$ time units (integrated without the tangent dynamics), the spectra were computed by the QR method over $T=10^{4}$ time units (reorthonormalization interval $5$ time units).
For each $k\in[0.6, 1.8]$ (step $1\times10^{-3}$), the exponents were computed independently for five initial conditions drawn uniformly at random on $\TT^3$.

\bibliographystyle{abbrv}
\bibliography{refs}

\begin{thebibliography}{10}

\bibitem{Acebron2005}
J.~A. Acebr{\'o}n, L.~L. Bonilla, C.~J. P{\'e}rez~Vicente, F.~Ritort, and
  R.~Spigler.
\newblock The {K}uramoto model: a simple paradigm for synchronization
  phenomena.
\newblock {\em Reviews of Modern Physics}, 77:137--185, 2005.

\bibitem{Afraimovich1991}
V.~S. Afraimovich and L.~P. Shilnikov.
\newblock Invariant two-dimensional tori, their breakdown and stochasticity.
\newblock {\em American Mathematical Society Translations, Series 2},
  149:201--212, 1991.

\bibitem{Altmann2006}
E.~G. Altmann, G.~Cristadoro, and D.~Paz{\'o}.
\newblock Nontwist non-{H}amiltonian systems.
\newblock {\em Physical Review E}, 73:056201, 2006.

\bibitem{Bick2018}
C.~Bick, M.~J. Panaggio, and E.~A. Martens.
\newblock Chaos in {K}uramoto oscillator networks.
\newblock {\em Chaos: An Interdisciplinary Journal of Nonlinear Science},
  28(7):071102, 2018.

\bibitem{Bick2011}
C.~Bick, M.~Timme, D.~Paulikat, D.~Rathlev, and P.~Ashwin.
\newblock Chaos in symmetric phase oscillator networks.
\newblock {\em Physical Review Letters}, 107:244101, 2011.

\bibitem{Chiba2015}
H.~Chiba.
\newblock A proof of the {K}uramoto conjecture for a bifurcation structure of
  the infinite-dimensional {K}uramoto model.
\newblock {\em Ergodic Theory and Dynamical Systems}, 35(3):762--834, 2015.

\bibitem{delCastilloNegrete1996}
D.~del Castillo-Negrete, J.~M. Greene, and P.~J. Morrison.
\newblock Area preserving nontwist maps: periodic orbits and transition to
  chaos.
\newblock {\em Physica D}, 91:1--23, 1996.

\bibitem{Gelfreich1999}
V.~G. Gelfreich.
\newblock A proof of the exponentially small transversality of the separatrices
  for the standard map.
\newblock {\em Communications in Mathematical Physics}, 201:155--216, 1999.

\bibitem{Gonchenko2017}
A.~S. Gonchenko, S.~V. Gonchenko, A.~O. Kazakov, and D.~V. Turaev.
\newblock On the phenomenon of mixed dynamics in {P}ikovsky--{T}opaj system of
  coupled rotators.
\newblock {\em Physica D}, 350:45--57, 2017.

\bibitem{Karatetskaia2025}
E.~Karatetskaia, A.~Kazakov, K.~Safonov, and D.~Turaev.
\newblock Robust chaos in a totally symmetric network of four phase
  oscillators.
\newblock {\em Physical Review Letters}, 134(16):167201, 2025.

\bibitem{Katok1980}
A.~Katok.
\newblock Lyapunov exponents, entropy and periodic orbits for diffeomorphisms.
\newblock {\em Publications Math{\'e}matiques de l'IH{\'E}S}, 51:137--173,
  1980.

\bibitem{Kuramoto1975}
Y.~Kuramoto.
\newblock Self-entrainment of a population of coupled non-linear oscillators.
\newblock In H.~Araki, editor, {\em International Symposium on Mathematical
  Problems in Theoretical Physics}, volume~39 of {\em Lecture Notes in
  Physics}, pages 420--422. Springer, Berlin, 1975.

\bibitem{Kuramoto1984}
Y.~Kuramoto.
\newblock {\em Chemical Oscillations, Waves, and Turbulence}.
\newblock Springer, Berlin, 1984.

\bibitem{LambRoberts1998}
J.~S.~W. Lamb and J.~A.~G. Roberts.
\newblock Time-reversal symmetry in dynamical systems: a survey.
\newblock {\em Physica D}, 112:1--39, 1998.

\bibitem{Lerman2012}
L.~M. Lerman and D.~V. Turaev.
\newblock Breakdown of symmetry in reversible systems.
\newblock {\em Regular and Chaotic Dynamics}, 17:318--336, 2012.

\bibitem{Maistrenko2005}
Y.~L. Maistrenko, O.~V. Popovych, and P.~A. Tass.
\newblock Chaotic attractor in the {K}uramoto model.
\newblock {\em International Journal of Bifurcation and Chaos}, 15:3457--3466,
  2005.

\bibitem{Moser1962}
J.~Moser.
\newblock On invariant curves of area-preserving mappings of an annulus.
\newblock {\em Nachr. Akad. Wiss. G\"ottingen, Math.-Phys. Kl. II}, pages
  1--20, 1962.

\bibitem{Neishtadt1984}
A.~I. Neishtadt.
\newblock The separation of motions in systems with rapidly rotating phase.
\newblock {\em Journal of Applied Mathematics and Mechanics}, 48:133--139,
  1984.

\bibitem{OttAntonsen2008}
E.~Ott and T.~M. Antonsen.
\newblock Low dimensional behavior of large systems of globally coupled
  oscillators.
\newblock {\em Chaos}, 18:037113, 2008.

\bibitem{PikovskyBook2001}
A.~Pikovsky, M.~Rosenblum, and J.~Kurths.
\newblock {\em Synchronization: A Universal Concept in Nonlinear Sciences}.
\newblock Cambridge University Press, Cambridge, 2001.

\bibitem{Popovych2005}
O.~V. Popovych, Y.~L. Maistrenko, and P.~A. Tass.
\newblock Phase chaos in coupled oscillators.
\newblock {\em Physical Review E}, 71:065201(R), 2005.

\bibitem{Rodrigues2016}
F.~A. Rodrigues, T.~K.~D. Peron, P.~Ji, and J.~Kurths.
\newblock The {K}uramoto model in complex networks.
\newblock {\em Physics Reports}, 610:1--98, 2016.

\bibitem{SandersVerhulst2007}
J.~A. Sanders, F.~Verhulst, and J.~Murdock.
\newblock {\em Averaging Methods in Nonlinear Dynamical Systems}.
\newblock Springer, New York, 2nd edition, 2007.

\bibitem{Sevryuk1986}
M.~B. Sevryuk.
\newblock {\em Reversible Systems}, volume 1211 of {\em Lecture Notes in
  Mathematics}.
\newblock Springer, Berlin, 1986.

\bibitem{Shinohara1997}
S.~Shinohara and Y.~Aizawa.
\newblock The breakup condition of shearless {KAM} curves in the quadratic map.
\newblock {\em Progress of Theoretical Physics}, 97:379--385, 1997.

\bibitem{Shinohara1998}
S.~Shinohara and Y.~Aizawa.
\newblock Indicators of reconnection processes and transition to global chaos
  in nontwist maps.
\newblock {\em Progress of Theoretical Physics}, 100(2):219--233, Aug. 1998.

\bibitem{Strogatz2000}
S.~H. Strogatz.
\newblock From {K}uramoto to {C}rawford: exploring the onset of synchronization
  in populations of coupled oscillators.
\newblock {\em Physica D}, 143:1--20, 2000.

\bibitem{Strogatz1991}
S.~H. Strogatz and R.~E. Mirollo.
\newblock Stability of incoherence in a population of coupled oscillators.
\newblock {\em Journal of Statistical Physics}, 63(3):613--635, 1991.

\bibitem{Strogatz1992}
S.~H. Strogatz, R.~E. Mirollo, and P.~C. Matthews.
\newblock Coupled nonlinear oscillators below the synchronization threshold:
  relaxation by generalized {L}andau damping.
\newblock {\em Physical Review Letters}, 68(18):2730, 1992.

\bibitem{Topaj2002}
D.~Topaj and A.~Pikovsky.
\newblock Reversibility vs.\ synchronization in oscillator lattices.
\newblock {\em Physica D}, 170:118--130, 2002.

\bibitem{Wurm2005}
A.~Wurm, A.~Apte, K.~Fuchss, and P.~J. Morrison.
\newblock Meanders and reconnection--collision sequences in the standard
  nontwist map.
\newblock {\em Chaos: An Interdisciplinary Journal of Nonlinear Science},
  15(2):023108, May 2005.

\end{thebibliography}

\end{document}